\documentclass[twocolumn,epjc3]{svjour3mod}  
\journalname{Eur. Phys. J. C}
\usepackage[utf8]{inputenc}
\usepackage{epsfig,amsfonts,amssymb,latexsym,amsmath,bm,color,array,epsfig,graphics,dsfont}
\usepackage{enumitem} 
\usepackage{amsmath}
\usepackage{amssymb}
\usepackage{physics} 
\usepackage{lastpage}
\usepackage{graphicx}
\usepackage{xcolor}
\usepackage[colorlinks,citecolor=blue,urlcolor=blue,linkcolor=blue,breaklinks]{hyperref}
\usepackage{balance,cite}
\usepackage{booktabs}
\usepackage{multirow}
\usepackage{subcaption}

\newcommand{\beq}{\begin{equation}}
	\newcommand{\eeq}{\end{equation}}
\newcommand{\bea}{\begin{eqnarray}}
	\newcommand{\eea}{\end{eqnarray}}

\newcommand{\non}{\nonumber}

\allowdisplaybreaks[1]

\numberwithin{equation}{section}

\newcommand{\mdse}{M_{D_{s1}}}
\newcommand{\mds}{M_{D_{s}}}
\newcommand{\mdstar}{M_{D^*}}
\newcommand{\mpi}{M_{\pi}}
\newcommand{\mk}{M_{K}}
\newcommand{\md}{M_{D}}

\begin{document}
\emergencystretch 3em

\title{Dispersive analysis of $D_{s1}(2460)^{+} \rightarrow D_s^{+} \pi^{+} \pi^{-}$ in the $D^* K$ molecular picture}

\author{\mbox{Hai-Long~Fu}\thanksref{add1,add2} \and \nolinebreak[4]
	\mbox{Feng-Kun~Guo}\thanksref{add3,add4,e2} \and \nolinebreak[4]
	Christoph~Hanhart\thanksref{add1,e3} \and \nolinebreak[4]
	\mbox{Yong-Hui~Lin}\thanksref{add5,add6,e4} \and \nolinebreak[4]
	\mbox{Ulf-G.~Mei{\ss}ner}\thanksref{add2,e5} \and 
	\mbox{Meng-Na~Tang}\thanksref{add7,e6}}

\thankstext{e1}{e-mail:~h.fu@fz-juelich.de}
\thankstext{e2}{e-mail:~fkguo@itp.ac.cn}
\thankstext{e3}{e-mail:~c.hanhart@fz-juelich.de}
\thankstext{e4}{e-mail:~yonghuil@buaa.edu.cn}
\thankstext{e5}{e-mail:~meissner@hiskp.uni-bonn.de}
\thankstext{e6}{e-mail:~404126@ycu.edu.cn}

\institute
{Institute for Advanced Simulation (IAS-4) and Cluster of Excellence ``Color meets Flavor'', Forschungszentrum J\"ulich, D-52425 J\"ulich, Germany \label{add1}
	\and
    Helmholtz-Institut f\"ur Strahlen- und Kernphysik, Bethe Center for Theoretical Physics and Cluster of Excellence ``Color meets Flavor'', Universit\"at Bonn, 53115 Bonn, Germany \label{add2}
	\and 
    Institute of Theoretical Physics, Chinese Academy of Sciences, Beijing 100190, China \label{add3}
	\and
	School of Physical Sciences, University of Chinese Academy of Sciences, Beijing 100049, China\label{add4}
	\and
    Peng Huanwu Collaborative Center for Research and Education, International Institute for Interdisciplinary
	and Frontiers, Beihang University, Beijing 100191, China\label{add5}
    \and
	Technische Universit\"at Darmstadt, Department of Physics, 64289 Darmstadt, Germany \label{add6}
	\and
	School of Mathematics and Information Technology, Yuncheng University, Yuncheng 044000, China \label{add7}
}
\date{}

\maketitle

\begin{abstract}
	We study the decay $D_{s1}(2460)^+{\to} D_s^+\pi^+\pi^-$ in the $D^*K$ molecular picture. The dispersive decay amplitude includes the isoscalar $S$-wave $\pi\pi$ final-state interaction and the isovector $DK\to D_s\pi$ rescattering amplitude from unitarized chiral perturbation theory at next-to-leading order. The calculation reproduces the dipion double peak predicted in our earlier work and observed by LHCb. It also describes the $D_s^+\pi^+$ spectra, including the double peak after a dipion-invariant-mass cut, without an explicit $T_{c\bar{s}}(2327)$ contribution. Consequently, we get a partial width of $13.0\pm0.3$~keV for $D_{s1}(2460)^+\to D_s^+\pi^+\pi^-$. Applied to $D_{s1}(2536)^+\to D_s^+\pi^+\pi^-$, the same framework yields a single broad dipion peak, as observed by LHCb.
    This comparison reinstates the double-bump structure in the dipion invariant mass distribution of the $D_{s1}(2460)$ decay as a smoking gun for the $D^*K$ molecular structure of the $D_{s1}(2460)$.
	We also update the pole content in the isovector $S$-wave $DK$-$D_s\pi$ amplitude: a pair of shadow poles are located on remote Riemann sheets and lead to a cusp at the $DK$ threshold instead of a Breit-Wigner-like resonance.
\end{abstract}

\section{Introduction}
\label{sec:intro}

In 2020, two structures, the $X_{0}(2900)$ and $X_{1}(2900)$, were observed in the $D^-K^+$ invariant mass distribution, with spin-0 and spin-1, respectively~\cite{LHCb:2020bls,LHCb:2020pxc}. Those states involve an exotic quark configuration, comprising both $\bar c$ and $\bar s$ quarks and thus corresponding to $T_{cs}$ states according to the Particle Data Group naming scheme~\cite{ParticleDataGroup:2026mpi}. Subsequently, in 2023, the LHCb Collaboration identified two new structures $T_{c\bar s} (2900)^0$ and $T_{c\bar s} (2900)^{++}$ in the $D_s^+\pi^-$ and $D_s^+\pi^+$ invariant mass distributions, with quantum numbers $J^{P}=0^+$~\cite{LHCb:2022sfr,LHCb:2022lzp}. Their decay modes suggest that these are tetraquark states with the quark content $c \bar s d \bar u$, $c \bar s u \bar d$, respectively. 

There have been attempts to describe these states as hadronic molecules. For example, an isoscalar $D^*\bar K^*$ molecule was predicted with spins $J=0,~1,$ and $2$ in Refs.~\cite{Molina:2010tx,Molina:2020hde}, being consistent with the recent observation of the $T_{cs}(2900)$, while the $T_{c\bar{s}}(2900)$ can be reproduced by a cusp~\cite{Molina:2010tx,Molina:2022jcd}, which is attributed to a virtual state~\cite{Duan:2023lcj}.
The existence of such molecular states are also anticipated as a paradigm beyond the conventional quark model as discussed in Ref.~\cite{Du:2017zvv}: The main components of the $D_{s0}^*(2317)$ and $D_{s1}(2460)$ are isoscalar $DK$ and $D^*K$ molecules, respectively~\cite{Barnes:2003dj,vanBeveren:2003kd,Kolomeitsev:2003ac,Chen:2004dy,Guo:2006fu,Guo:2006rp}, which is supported by analyses of lattice results~\cite{Liu:2012zya, MartinezTorres:2014kpc, Bali:2017pdv, Albaladejo:2018mhb, Cheung:2020mql, Yang:2021tvc}, and the isoscalar $D^{(*)}\bar K$ support near-threshold virtual states~\cite{Albaladejo:2016lbb,Du:2017zvv,Cheung:2020mql} (for a review of these states and their nonstrange partners, see Ref.~\cite{Guo:2023wkv}),
although
 the interactions of kaons pseudo-Nambu-Goldstone bosons with matter fields are relatively weak at low energies because of the chiral symmetry of quantum chromodynamics (QCD). It is 
 therefore interesting to also study systems, where 
  the kaons are replaced by other strange mesons such as the $K^*$ or $\bar K^*$, which may  lead to an even stronger $S$-wave attraction and thus
  additional isoscalar molecular states. 
Such a picture would predict the existence of heavy-quark spin partners of both $T_{cs}(2900)$ and $T_{c\bar{s}}(2900)$ to be located about $m_{D^*}-m_{D}\approx 140$~MeV below their masses. 
Such a $D\bar K^*$ with a mass around 2.76~GeV was predicted in Ref.~\cite{Gamermann:2007fi}.

A smoking gun experimental evidence for the molecular nature of the $D_{s0}^*(2317)$ and $D_{s1}(2460)$ is still lacking.
One traditional observable that was proposed is the total widths of the two states, which should be of the order of 100~keV in the hadronic molecule picture~\cite{Faessler:2007gv, Liu:2012zya, Guo:2018kno, Fu:2021wde}, but are much smaller otherwise~\cite{Godfrey:2003kg, Colangelo:2003vg, Bardeen:2003kt}.
However, such a measurement is challenging.

A new observable that was recently proposed in Ref.~\cite{Tang:2023yls} is the $\pi^+\pi^-$ invariant mass distribution from the isospin-conserving decay $D_{s1}(2460)^+ \to D_s^+\pi^+\pi^-$. 
In the $D^*K$ molecular scenario, the $\pi^+\pi^-$ invariant mass distribution exhibits a distinct double-bump structure, driven by loop diagrams involving the $D^*K$ intermediate state and $\pi\pi$ final state interactions. 
In contrast, the compact state picture, where the $D_{s1}D^*K$ coupling is negligible, predicts a single broad peak in the distribution. 

Very recently, the LHCb Collaboration reported their measurements on this three-body decay, where a clear two-peak structure was observed in the measured $\pi^+\pi^-$ invariant mass distribution~\cite{LHCb:2024iuo}. 
The double-bump structure qualitatively agrees with the prediction in Ref.~\cite{Tang:2023yls}, but for a more quantitative comparison, we need to perform a detailed analysis, including effects that were neglected in Ref.~\cite{Tang:2023yls}, such as a nonperturbative treatment of the isovector $DK\to D_s\pi$ rescattering. 
In particular, in Ref.~\cite{Guo:2009ct}, a pole was predicted in the $D_s\pi$-$DK$ coupled-channel system, which is located on a remote Riemann sheet of the complex energy plane, and thus should manifest as a cusp effect at the $D K$ threshold in the $D_s\pi$ invariant mass distribution. 

In addition to the double-bump structure in the $\pi\pi$ invariant mass distribution, LHCb also reported a resonance-like structure in $D_s^+\pi^+$ invariant mass distribution, and a new open-charm tetraquark state $T_{c\bar{s}}(2327)$ was introduced to describe the data in the LHCb analyses~\cite{LHCb:2024iuo,Wang:2024fsz}. 
The LHCb data was later also analyzed in Refs.~\cite{Wang:2024fsz,Roca:2025lij,Yang:2025dcg}. However, none of these analyses have taken a full account of the effects of $\pi\pi$ final-state interaction, nonperturbative $D\bar K$-$D_s\pi$ rescattering, and the strong $D_{s1}D^*K$ coupling. In this work, we revisit the $D_{s1}(2460)^+ \to D_s^+\pi^+\pi^-$ process in the dispersive framework, and show that the LHCb data of both the $\pi\pi$ and $D_s\pi$ invariant mass distributions can be well described in the molecular picture of the $D_{s1}(2460)$.\footnote{Preliminary results of this analysis were presented at the 15th International Conference on Hypernuclear and Strange Particle Physics (HYP2025)~\cite{Guo:HYP2025}.}

\section{Chiral Lagrangians and scattering potentials}
\label{sec:chiral}

The leading-order (LO) interaction of the charmed pseudoscalar mesons with two Goldstone bosons follows from the chirally covariant kinetic term~\cite{Burdman:1992gh,Wise:1992hn,Yan:1992gz,Guo:2009ct}
\begin{equation}
	{\cal L}^{(1)} = {\cal D}_{\mu}P{\cal
		D}^{\mu}P^{\dagger}-{\overset{_\circ}{M}}_{D}^{2} PP^{\dagger},
\end{equation}
with $P=(D^0,D^+,D_s^+)$ collecting the charmed mesons with the chiral-limit mass $\overset{_\circ}{M}_D$. The covariant derivatives are
\begin{align}
	{\cal D}_{\mu}P &= \partial_{\mu}P-P\Gamma_{\mu}, \notag\\
	{\cal D}_{\mu}P^\dagger &= \partial_{\mu}P^\dagger+\Gamma_{\mu}P^\dagger .
\end{align}
We define the chiral connection $\Gamma_\mu$ and the axial vector $u_\mu$ as
\begin{align}
	\Gamma_{\mu} &= \tfrac12\left(u^{\dagger}\partial_{\mu}u+u\partial_{\mu}u^{\dagger}\right),\notag\\
	u_{\mu} &= i u^{\dagger}\partial_{\mu}Uu^{\dagger}
	= i\left(u^{\dagger}\partial_{\mu}u-u\partial_{\mu}u^{\dagger}\right),
\end{align}
where
\bea%
U = \exp \left( \frac{\sqrt{2}i\phi}{F_{\pi}}\right),\quad u^2=U~,
\eea%
with $F_{\pi}$ the pion decay constant in the chiral limit. 
The Goldstone bosons are collected in the matrix-valued field
\bea%
\label{eq:phi}
\phi =
\left(
\begin{array}{c c c}
	\frac{1}{\sqrt{2}}\pi^0+\frac{1}{\sqrt{6}} \eta & \pi^+ & K^+ \\
	\pi^- & - \frac{1}{\sqrt{2}}\pi^0+\frac{1}{\sqrt{6}} \eta & K^0 \\
	K^- & \bar K ^0 & -\frac{2}{\sqrt{6}} \eta \\
\end{array}
\right) .
\eea%
The next-to-leading-order (NLO) chiral Lagrangian for pseudoscalar charmed mesons reads~\cite{Guo:2008gp,Guo:2009ct}
\begin{align}%
\label{eq:L2str} {\cal L}^{(2)} ={}& P \bigl(
-h_0\langle\chi_+\rangle - h_1\chi_+ + h_2\left\langle
u_{\mu}u^{\mu} \right\rangle - h_3u_{\mu}u^{\mu}
\bigr) P^\dag \non\\
& + {\cal D}_{\mu} P \bigl( h_4\langle u^{\mu}u^{\nu}\rangle - h_5
\{u^{\mu},u^{\nu}\}  
\bigr) {\cal
	D}_{\nu} P^\dag, \nonumber\\ &&
\end{align}%
where $\chi_+ = u^\dagger \chi u^\dagger + u\chi u$ and $\langle\cdot\rangle$ denotes a trace in the light-quark flavor space.
The quark mass matrix is diagonal
\begin{equation}
	\chi = 2B\cdot {\rm diag}\left(m_u,m_d,m_s\right)~,
\end{equation}
with $B= |\langle 0 |\bar q q |0\rangle|/F_{\pi}^2 $. The unknown coefficients $h_i (i=0, \ldots ,5)$ are the pertinent low-energy constants (LECs). At ${\mathcal O}(p^2)$, $h_1$ can be determined
from the mass differences among the $D$-mesons as
$h_1=0.42$~\cite{Guo:2008gp}. The $h_6$ term is dropped since it is suppressed due to the commutator structure. The other $\{h_{i}\}$ parameters have been determined from the lattice QCD calculation of several scattering lengths at unphysical quark masses~\cite{Liu:2012zya}.

The resulting scattering amplitude for the scattering of a light meson $\phi_1$ off a charmed meson $P_1$ into a light meson $\phi_2$ and a charmed meson $P_2$, $P_1(p_1)\phi_1(p_2) \to P_2(p_3) \phi_2(p_4)$, 
up to NLO in chiral perturbation theory reads
\begin{align}
	\label{eq:vstu}
	V(s,t,u) = \frac1{F_{\pi}^2} \bigg[\frac{C_{\rm LO}}{4}(s-u) - 4 C_0 h_0 +
	2 C_1 h_1 \notag\\
	- 2C_{24} H_{24}(s,t,u) + 2C_{35} H_{35}(s,t,u) \bigg],
\end{align}
where 
\beq
H_{24}(s,t,u) = 2 h_2 p_2\cdot p_4 + h_4 (p_1\cdot p_2 p_3\cdot p_4 +
p_1\cdot p_4 p_2\cdot p_3), 
\eeq
and 
\beq
H_{35}(s,t,u) = h_3 p_2\cdot p_4 + h_5
(p_1\cdot p_2 p_3\cdot p_4 + p_1\cdot p_4 p_2\cdot p_3),
\eeq 
with the Mandelstam variables $s=(p_1+p_2)^2$, $t=(p_1-p_3)^2$, and $u=(p_1-p_4)^2$. 
The coefficients in
all the amplitudes for the Goldstone boson-heavy meson scattering are
given in Table~\ref{tab:ci}~\cite{Liu:2012zya}.

For the later calculation of the decay process, we also need the LO axial coupling between the pseudoscalar and vector charmed mesons~\cite{Wise:1992hn,Yan:1992gz,Tang:2023yls}. In terms of relativistically normalized fields as used above, the relevant interaction is
\begin{equation}\label{eq:axial}
	{\cal L}_{\rm A} =
	\tilde g \left(P^{*\mu}u_\mu P^\dagger + P u_\mu P^{*\mu\dagger}\right),
\end{equation}
where $P^*_\mu=(D_\mu^{*0},D_\mu^{*+},D_{s,\mu}^{*+})$, and the axial coupling $\tilde g$ has mass dimension one. It is related to the dimensionless coupling $g\simeq 0.57$ via $\tilde g = g\sqrt{\mathring M_D\mathring M_{D^*}}$, where $\mathring M_D$ and $\mathring M_{D^*}$ are the masses of the respective triplets in the chiral limit (later in the decay calculations physical masses of the respective charmed mesons will be used in such normalization factors). The terms linear and cubic in light pseudoscalar-meson field $\phi$ in $u_\mu$ generate the $P^*P\phi$ and $P^*P\phi^3$ vertices, respectively.

\begin{table*}[t]
	\begin{center}
    \caption{\label{tab:ci}The coefficients in the scattering
			amplitudes. Here, $S$ ($I$) denotes the total strangeness (isospin)
			of the two--meson system~\cite{Liu:2012zya}.}
		\renewcommand{\arraystretch}{1.2}
		\begin{tabular}{l c | c c c c c }\hline
			$(S,I)$ & Channels & $C_{\rm LO}$ & $C_0$ & $C_1$ & $C_{24}$ & $C_{35}$
			\\
			\hline
			$(-1,0)$      & $D\bar{K}\to D\bar K$   & $-1$  & $M_K^2$ & $M_K^2$  & 1 & $-1$
			\\
			$(-1,1)$      & $D\bar{K}\to D\bar K$   & 1     & $M_K^2$ & $-M_K^2$ & 1 & 1 
			\\
			$(2,\frac12)$ & $D_sK\to D_sK$          & 1     & $M_K^2$ & $-M_K^2$ & 1 & 1 
			\\
			$(0,\frac32)$ & $D\pi\to D\pi$          & 1 & $M_\pi^2$ & $-M_\pi^2$ & 1 & 1
			\\
			$(1,1)$       & $D_s\pi\to D_s\pi$      & 0   & $M_\pi^2$ & 0        & 1 & 0 
			\\
			& $D K\to D K$            & 0     & $M_K^2$ & 0        & 1 & 0 
			\\
			& $D K\to D_s\pi$   & 1 & 0 & $-(M_K^2+M_\pi^2)/2$ & 0    & 1
			\\
			$(1,0)$       & $D K\to D K$            & $-2$ & $M_K^2$ & $-2M_K^2$ & 1 & 2
			\\
			& $D_s\eta\to D_s\eta$ & 0 & $M_\eta^2$ & $-2M_\eta^2+2M_\pi^2/3$
			& 1 & $\frac43$
			\\
			& $D K\to D_s\eta$ & $-\sqrt{3}$ & 0 &
			$-\sqrt{3}(5M_K^2-3M_\pi^2)/6$ & 0 & $\frac1{\sqrt{3}}$ 
			\\  
			$(0,\frac12)$ & $D\pi\to D\pi$       & $-2$    & $M_\pi^2$ & $-M_\pi^2$ & 1 & 1
			\\
			& $D\eta\to D\eta$     & 0 & $M_\eta^2$& $-M_\pi^2/3$& 1
			& $\frac13$ 
			\\
			& $D_s\bar K\to D_s\bar K$& $-1$& $M_K^2$& $-M_K^2$& 1 & 1 
			\\ 
			& $D\eta\to D\pi$     & 0 & 0 & $-M_\pi^2$ & 0 & 1 
			\\
			& $D_s\bar K\to D\pi$ & $-\frac{\sqrt{6}}{2}$ & 0 &
			$-{\sqrt{6}}(M_K^2+M_\pi^2)/4$ & 0 & $\frac{\sqrt{6}}{2}$
			\\
			& $D_s\bar K\to D\eta$& $-\frac{\sqrt{6}}{2}$ & 0 &
			${\sqrt{6}}(5M_K^2-3M_\pi^2)/12$ & 0 & $-\frac1{\sqrt{6}}$
			\\
			\hline
		\end{tabular}
	\end{center}
\end{table*}

\section{Unitarization and pole positions}
\label{sec:pole}

In unitarized chiral perturbation theory (UChPT), the amplitude is given by~\cite{Oller:1997ti, Oller:1998zr, Oller:2000fj}
\begin{equation}
	\label{eq:uni} T(s)=V(s)\left[1- G(s)\cdot V(s)\right]^{-1},
\end{equation}
with $V(s)$ the $S$-wave projection of the scattering amplitude $V(s,t,u)$ given in Eq.~(\ref{eq:vstu}). $G(s)$ is the scalar two-meson loop integral regularized by a subtraction constant $\tilde a(\mu)$ with $\mu$ denoting
the scale of the dimensional regularization, which will be taken to be 1~GeV. The analytical expression of the loop integral is
\begin{align}
	&G(s) = \frac{1}{16\pi^2}\bigg\{\tilde{a}(\mu)+\ln{\frac{m_2^2}{\mu^2}}
	+\frac{m_1^2-m_2^2+s}{2s}\ln{\frac{m_1^2}{m_2^2}}\\ \nonumber
	&+\frac{\sigma}{2s}\left[ \ln({s-m_1^2+m_2^2+\sigma}) \right.-\ln({-s+m_1^2-m_2^2+\sigma})\\\nonumber &+\left.\ln({s+m_1^2-m_2^2+\sigma})-\ln({-s-m_1^2+m_2^2+\sigma}) \right]
	\bigg\},
\end{align}
with $\sigma=\left\{[s-(m_1+m_2)^2][s-(m_1-m_2)^2]\right\}^{1/2}$ and $m_{1,2}$ are the masses of the particles in the loop. 
For coupled channels, $T(s)$ and $V(s)$ are matrices in the channel space and $G(s)$ is diagonal with each entry evaluated using the particle masses in the corresponding channel.

\begin{figure}[htbp]
	\centering
	\includegraphics[width=0.48\textwidth]{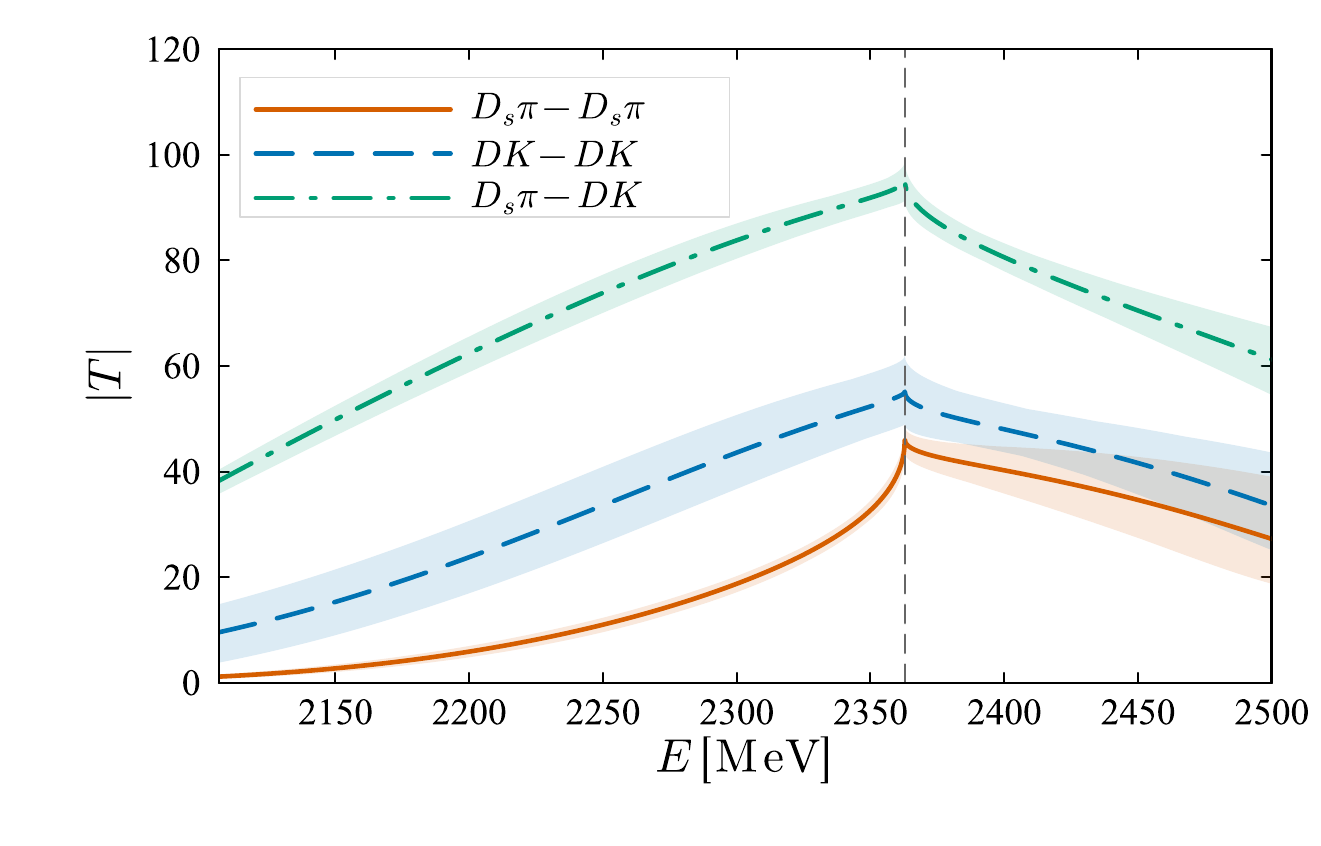}
	\caption{ \label{fig:TDK}Lineshape of the modulus of the $T$-matrix in the $DK$-$D_{s}\pi$ coupled-channel system calculated using the LECs determined in Ref.~\cite{Liu:2012zya}. The vertical line marks the $DK$ threshold.}
\end{figure}

\begin{figure}[htbp]
	\centering
	\includegraphics[width=0.48\textwidth]{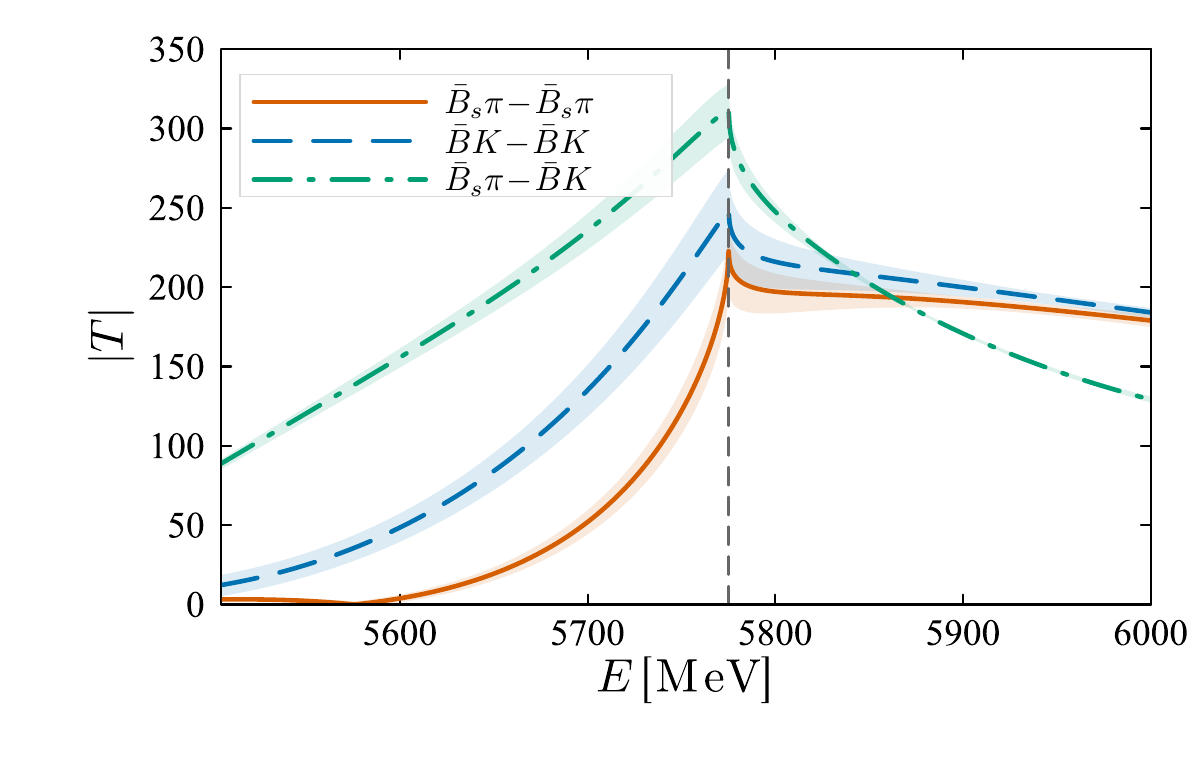}
	\caption{ \label{fig:TBK}Lineshape of the modulus of the $T$-matrix in the $\bar BK$-$\bar B_s\pi$ coupled-channel system calculated using the LECs determined using heavy-quark flavor symmetry from those determined in Ref.~\cite{Liu:2012zya} (see Ref.~\cite{Albaladejo:2016lbb}). The vertical line marks the $\bar BK$ threshold.
	} 
\end{figure}

\begin{table}[t]
	\begin{center}
		\caption{\label{tab:poles}Poles in the $(S,I)=(1,1)$ sectors. The last column gives the corresponding Riemann sheet (RS), labeled by the signs of $\operatorname{Im}k_1$ and  $\operatorname{Im}k_2$, with $k_1$ and $k_2$ the analytic continuation of the center-of-mass momentum for the channels with the lower and higher thresholds, respectively.
			All masses/energies are given in units of MeV.  }
		\renewcommand{\arraystretch}{1.3}
		\begin{tabular}{l|ccc}\hline
			Channels & Re & Im & RS \\
			\hline%
			$D_s\pi\text{-}DK$ & $2221^{+16}_{-12}$ & $ -169^{+23}_{-19}$ & $(-,-)$  \\
			& $2454^{+54}_{-35}$ & $ -267^{+5}_{-6}$  & $(-,+)$ \\
			$D_s^*\pi\text{-}D^*K$ & $2341^{+20}_{-13}$ & $ -211^{+16}_{-14}$ & $(-,-)$ \\
			& $2547^{+56}_{-37}$ & $ -322^{+6}_{-6}$  & $(-,+)$ \\
			$\bar B_s\pi\text{-}\bar BK$ & $5682^{+12}_{-10}$ & $ -152^{+14}_{-12}$ & $(-,-)$ \\
			& $5326^{+3}_{-5}$ & $ -387^{+11}_{-9}$  & $(-,+)$ \\
			$\bar B_s^*\pi\text{-}\bar B^*K$ & $5732^{+11}_{-9}$ & $ -167^{+13}_{-11}$ & $(-,-)$\\
			& $5374^{+3}_{-5}$ & $ -387^{+11}_{-8}$  & $(-,+)$ \\
			\hline
		\end{tabular}
	\end{center}
\end{table}
By solving the Lippmann-Schwinger equation Eq.~\eqref{eq:uni}, the pole positions in the amplitudes of various $(S,I)$ channels can be obtained, where $S$ and $I$ denote strangeness and isospin, respectively.
The pole positions for $(S,I)=(1,0), (0,1/2)$ and $(-1,0)$ channels calculated using the parameters obtained from fitting to lattice results of scattering lengths in Ref.~\cite{Liu:2012zya} has been reported in Refs.~\cite{Liu:2012zya,Albaladejo:2016hae,Du:2017zvv}, updating the results in Ref.~\cite{Guo:2009ct}, where naturalness and large-$N_c$ approximations were used to estimate the LECs.
A pole in the $(S,I)=(1,1)$ sector, which would correspond to a $T_{c\bar s0}$ state and has the same quantum numbers as the $T_{c\bar s}(2327)$ reported by LHCb~\cite{LHCb:2024iuo}, was also predicted in Ref.~\cite{Guo:2009ct}. 
Here we update the pole position using the parameters determined in Ref.~\cite{Liu:2012zya}.
For each two-body channel, the on-shell center-of-mass (c.m.) momentum $k_i(s)=\lambda^{1/2}(s,m_{i1}^2,m_{i2}^2)/(2\sqrt{s})$ introduces a unitarity cut extending from its threshold along the positive real axis. In the $(S,I)=(1,1)$ sector, the relevant coupled channels are isovector-$DK$ and $D_s\pi$. The two channel cuts give rise to four Riemann sheets, distinguished by the signs of the imaginary parts of $k_{D_{s}\pi}$ and $k_{DK}$, which are used to label the Riemann sheets in  Table~\ref{tab:poles}. 
The pole positions in the $(S,I)=(1,1)$ charm sectors are listed in Table~\ref{tab:poles}, with the sheet definitions specified in its caption. 
We also show the results for the spin and flavor partners obtained using heavy-quark spin and flavor symmetries. 
In particular,  heavy-quark spin symmetry relates the $S$-wave $D_s^*\pi$-$D^*K$ potential to the $D_s\pi$-$DK$ potential, and heavy-quark flavor symmetry further relates the bottom to the charm sectors.
Notice that the two poles in each coupled-channel system are shadow poles associated with a single structure; for a discussion of this effect for scalar nonstrange charmed meson, see Ref.~\cite{Guo:2006fu}.
The line shapes of the corresponding amplitudes are shown in Fig.~\ref{fig:TDK} and Fig.~\ref{fig:TBK}.
The amplitude line shapes in Fig.~\ref{fig:TDK} show no peak around 2.327~GeV, i.e., the Breit-Wigner mass of the $T_{c\bar s}$ ($2327\pm13\pm13$~MeV) reported by LHCb in Ref.~\cite{LHCb:2024iuo}. Nevertheless, the amplitudes exhibit a cusp at the $DK$ threshold. We will show in the next section that the nontrivial $D_s\pi$ invariant mass distribution in the $D_{s1}\to D_s\pi\pi$ observed by LHCb can be reproduced with this $DK\to D_s\pi$ unitarized amplitude after taking into account the $\pi\pi$ final-state interaction (FSI).


\section{$D_{s1}(2460)^+ \to D_s^+\pi^+\pi^-$ in the $D^*K$ molecule picture}
\label{sec:decay}
\begin{figure}[htbp]
	\centering
	\includegraphics[width=0.48\textwidth]{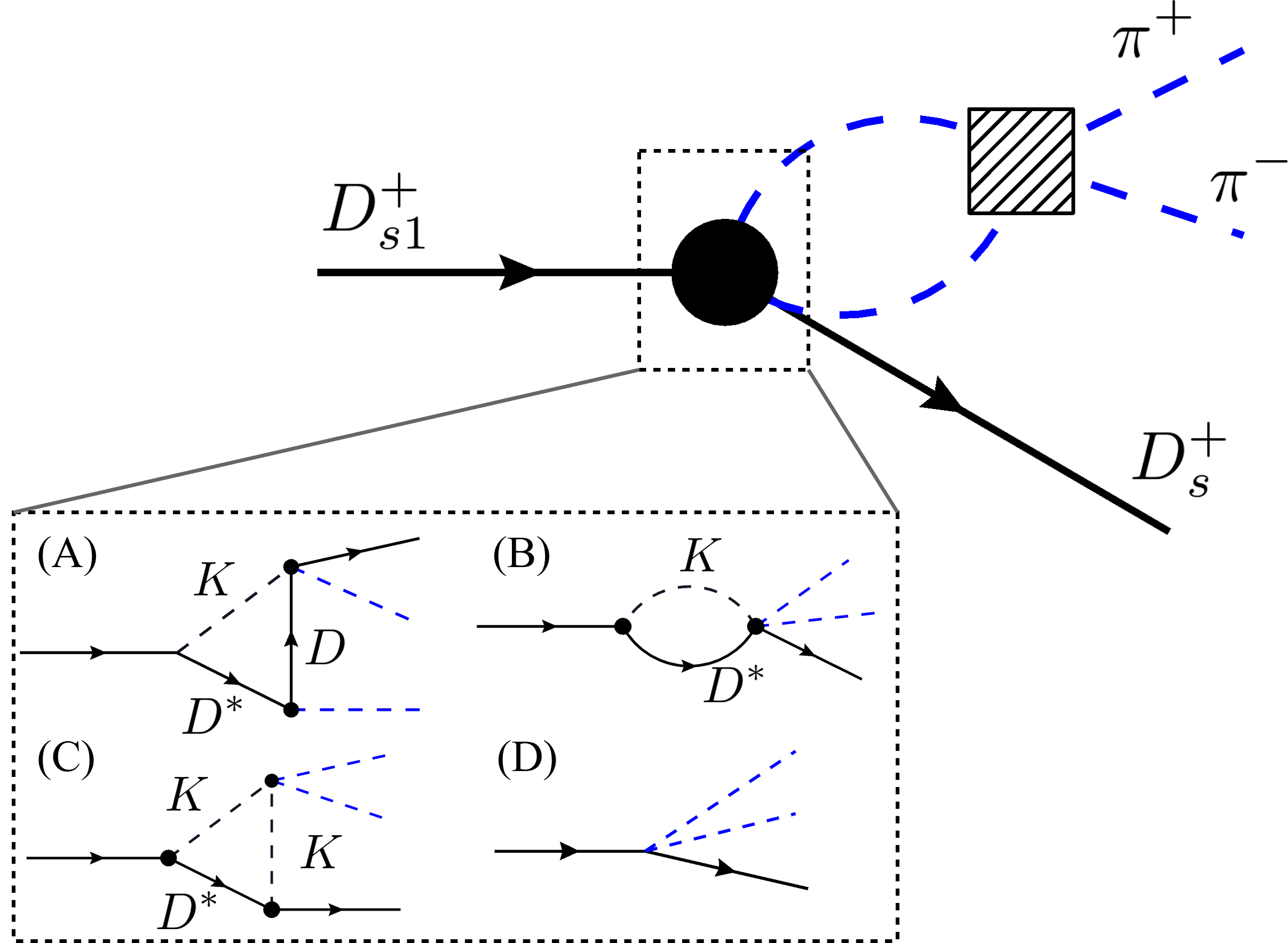}
	\caption{ \label{fig:decay}Mechanism of the isospin conserving decay of $D_{s1}(2460)^+ \to D_s^+\pi^+\pi^-$ through the $D^*K$ component with the $S$-wave $\pi\pi$ FSI included. Note that the NLO isovector $DK$-$D_s\pi$ amplitude is used in the kernel~(A) with the on-shell approximation. Here the hatched box includes both the direct two-pion emission from diagrams (A), (B), (C) and (D) and the $\pi\pi$ rescattering.
	The Feynman diagram were drawn using \texttt{FeynGame-2.1}~\cite{Harlander:2024qbn}.
	}
\end{figure}

Following Ref.~\cite{Tang:2023yls}, we consider the three-body decay of the $D_{s1}(2460)^+$ (denoted as $D_{s1}$ below) through its $D^*K$ component, as shown in Fig.~\ref{fig:decay}.
Diagrams (A), (B), and (C) use the axial vertices of Eq.~\eqref{eq:axial}. In diagram (A), the $D^*\to D\pi$ vertex is followed by the isovector $DK\to D_s\pi$ transition, diagram (B) includes the term cubic in $\phi$, and in diagram (C) the $D^*D_sK$ vertex is followed by the $K\bar K\to\pi\pi$ rescattering with the LO amplitude given by the Lagrangian ${F_\pi^2}\left\langle\partial_\mu U \partial^\mu U^{\dagger}\right\rangle/4$. 
A contact term, i.e., diagram (D), is also included, which also serves as the subtraction term for the dispersion relations that will be introduced to account for the isoscalar $S$-wave $\pi\pi$ FSI.
The $\pi\pi$ interaction
is included dispersively for all diagrams shown in 
Fig.~\ref{fig:decay}.
In this way, the broad $f_0(500)$ resonance is included automatically with properties consistent with those extracted from the scalar-isoscalar $\pi\pi$ scattering.

The $S$-wave coupling of $D_{s1}$ to its $D^*K$ component is introduced as in Ref.~\cite{Tang:2023yls},
\begin{equation}
	{{\cal L}_0}=\frac{g_0}{\sqrt{2}} D_{s 1}^\mu\left( D^{*+\dagger}_{\mu} K^{0\dagger}+D^{*0\dagger}_{\mu} K^{+\dagger}\right)+{\rm h.c.},
    \label{eq:Ds1D*K}
\end{equation}
where 
\begin{align}
g_0=10.1^{+0.8}_{-0.9}~\text{GeV} \label{eq:g0_2460}
\end{align}
is obtained from the $D_{s1}$ pole residue of the isoscalar $D^*K$ scattering amplitude in UChPT~\cite{Fu:2021wde}, using the LECs of Ref.~\cite{Liu:2012zya}. We take $F_\pi=92~{\rm MeV}$ and the dimensionless axial coupling $g=0.565\pm0.006$ from Ref.~\cite{Tang:2023yls}. In evaluating the decay amplitudes, we retain physical masses in the axial coupling vertices, which then carry $g\sqrt{M_D M_{D^*}}$ in diagram (A) and $g\sqrt{M_{D_s}M_{D^*}}$ in diagrams (B) and (C). The difference between these coefficients is a higher-order SU(3)-breaking effect.

First, we consider the kinematics of the decay $D_{s1}(p_0)\to D_s(p_1)+ \pi^+(p_2)+\pi^-(p_3)$. 
The on-shell relations read
\begin{equation}
	p_0^2=\mdse^2,\quad p_1^2=\mds^2,\quad p_2^2=p_3^2=\mpi^2.
\end{equation}
For the decay process, the three Mandelstam variables are defined as
\begin{equation}\label{eq:mandels}
	s=(p_0-p_1)^2,\quad t=(p_0-p_2)^2,\quad u=(p_0-p_3)^2,
\end{equation}
subject to the constraint $\Delta\equiv s+t+u=\mdse^2+\mds^2+2\mpi^2$.
In order to proceed, we resort  to the kinematics in the c.m. frame
of the two pions in the final state, where $\theta_s$ denotes the angle between
the three-momenta $\vec{p}_1$ and $\vec{p}_2$. Then we have 
\begin{equation}\label{eq:zs}
	z_s\equiv \cos\theta_s=\frac{s(t-u)}{\kappa_s(s)},
\end{equation}
where
\begin{equation}\label{eq:kappa}
	\kappa_s(s)=\lambda^{1/2}(s,\mdse^2,\mds^2)\lambda^{1/2}(s,\mpi^2,\mpi^2),
\end{equation}
with $\lambda$ the standard K\"all\`en triangle function,
\begin{equation}
	\lambda(a,b,c)=a^2+b^2+c^2-2 a b-2 a c-2 b c.
\end{equation}
Only two independent kinematic variables are needed in an one-to-three three-body decay.
One can express $u$ and $t$ in terms of $s$ and $z_s$ as 
\begin{equation}\label{eq:s-channel-ut}
	u(s,z_s)=t(s,-z_s)=\frac12\left(\Delta-s-\frac{\kappa_s(s)}{s}z_s\right).
\end{equation}
In this work, the one-loop amplitude of the $D_{s1}(p_0, \epsilon_{0}^{(\lambda)})\allowbreak \to D_s(p_1)+ \pi^+(p_2)+\pi^-(p_3)$ kernels are computed using the amplitude tool \texttt{Package-X}~\cite{Patel:2015tea} in Mathematica. 
$\epsilon_{0}^{(\lambda)}$ with $\lambda=-1,0,1$ refers to the polarization vector of the initial $D_{s1}(2460)$.
We then have 
\begin{align}
	&{\cal M}_A=-\frac{g_0 g\sqrt{\md \mdstar}}{16 \pi^2 F_\pi} \big[p_2\cdot \epsilon_{0}\: T(t) C_0^A(t)\notag\\
	&\hspace{4cm} +p_3\cdot \epsilon_{0}\: T(u) C_0^A(u)\big],\label{eq:ampA}\\
	&{\cal M}_B=+\frac{g_0 g\sqrt{\mds \mdstar}}{192 \pi^2 F_\pi^3}(p_1\cdot \epsilon_{0}) \notag\\
	&\hspace{4cm} \times B_0(\mdse^2,\mk^2,\mdstar^2),\label{eq:ampB}\\
	&{\cal M}_C=\frac1{8\pi^2}\frac{g_0 g \sqrt{\mds \mdstar}}{12 F_\pi^3}\bigg[(p_1\cdot \epsilon_{0})\notag\\
	&\phantom{xx}\times\bigg(B_0(\mds^2,\mdstar^2,\mk^2)+B_1(\mds^2,\mdstar^2,\mk^2)\notag\\
	&\phantom{xxxx}-(\mdse^2-\mk^2+s+t-2u)\:C_0^C(s)\notag\\
	&\phantom{xxxx}-(2\mdse^2-\mk^2+\mpi^2+2t-4u)\:C_2^C(s)\notag\\
	&\phantom{xxxx}-(\mdse^2+\mpi^2-s+t-2u)\:C_{22}^C(s)\notag\\
	&\phantom{xxxx}-(\mdse^2+\mpi^2+t-2u)\:C_{1}^C(s)\notag\\
	&\phantom{xxxx}-(\mdse^2+\mpi^2+t-2u)\:C_{12}^C(s)\bigg)\notag\\
	&\phantom{xx}+2(p_2\cdot \epsilon_{0}-2 p_3\cdot\epsilon_{0})\:C_{00}^C(s) \bigg]+\left(t\leftrightarrow u, p_2\leftrightarrow p_3\right),\label{eq:ampC}
\end{align}
where
\begin{align}
	C_0^A(t)&=C_0(\mdse^2,\mpi^2,t,\mk^2,\mdstar^2,\md^2),\notag\\
	C_i^C(s)&=C_i(\mdse^2,s,\mds^2,\mdstar^2,\mk^2,\mk^2).
\end{align}
Here, $T(u)$ and $T(t)$ in Eq.~\eqref{eq:ampA} are the $I=1$ $S$-wave $DK\to D_s\pi$ coupled-channel amplitudes in Eq.~\eqref{eq:uni}, evaluated at the corresponding $D_s\pi$ invariant mass squared. The potential entering Eq.~\eqref{eq:uni} is the $S$-wave projection of the NLO amplitude in Eq.~\eqref{eq:vstu}.
The $B_i$ and $C_i$ are Passarino-Veltman coefficient functions, with only $B_0$, $B_1$, and $C_{00}$ being ultraviolet (UV) divergent. In practice, all $C_i$ functions are reduced to the scalar three-point function $C_0$ using \texttt{Package-X}.
We define $\Delta_{\epsilon}=1/\epsilon-\gamma_{E}+\ln(4\pi)$, so all the divergent parts can be written as
\begin{align}
B^{\textrm{UV}}_{0}=\Delta_{\epsilon},\quad B^{\textrm{UV}}_{1}=-\frac{1}{2}\Delta_{\epsilon}, \quad C^{\textrm{UV}}_{00}=\frac{1}{4}\Delta_{\epsilon}.     
\end{align}
From Eq.~(\ref{eq:ampB}) and Eq.~(\ref{eq:ampC}), we obtain
\begin{align}
    \mathcal{M}^{\textrm{UV}}_{B}=\frac{1}{2}\frac{g_0g\sqrt{M_{D_s}M_{D^*}}}
{96\pi^2F_\pi^3}\Delta_{\epsilon}\left(\epsilon_{0}\cdot p_{1}\right), \\
\mathcal{M}^{\textrm{UV}}_{C}=\frac{3}{2}\frac{g_0g\sqrt{M_{D_s}M_{D^*}}}
{96\pi^2F_\pi^3}\Delta_{\epsilon} \left(\epsilon_{0}\cdot p_{1}\right).
\end{align}
Thus, the ultraviolet divergences $\mathcal{M}^{\textrm{UV}}_{B+C}\sim \epsilon_{0}\cdot p_{1}$ are absorbed into the local contact interaction corresponding to the diagram (D) in Fig.~\ref{fig:decay}. The finite part of this contact diagram can be shifted to the $\alpha(-2g_{0})\left(\epsilon_{0}\cdot p_{1}\right)$ term in Eq.~(\ref{eq:fullS}), leaving a finite renormalized decay amplitude. So in the following calculation we will omit all the UV-divergent terms $\Delta_{\epsilon}$ in $B_0$, $B_1$ and $C_{00}$ and use a finite $\alpha$. The dimensional regularization scale $\mu$ is set to $1$ GeV. 
To clarify the analytical structures of those amplitudes, the scalar tree-point functions $C_0$ are evaluated in the dispersive representation framework which is based on the Cutkosky rules~\cite{Cutkosky:1960sp}, see \ref{app:three-point} for the details. 
It gives 
\begin{equation}\label{eq:C0A}
	C_0^A(\beta_A,t)=\beta_A+\frac{t}{2\pi i}\int_{(\md+\mk)^2}^\infty d t^\prime \frac{{\rm disc}\:C_0^A(t^\prime)}{t^{\prime}(t^\prime-t-i\epsilon)},
\end{equation} 
and
\begin{align}\label{eq:C0C}
	&C_0^C(\beta_C,s)=\alpha_C+ \beta_C(s-s_0)\notag\\
    &\phantom{xx}+\frac{(s-s_0)^2}{2\pi i}\int_{4\mk^2}^\infty d s^\prime \frac{{\rm disc}\:C_0^C(s^\prime)}{(s^\prime-s-i\epsilon)(s^\prime-s_0)^2}\notag\\
	&\phantom{xx}+\frac{(s-s_0)^2}{2\pi i}\int_0^1 dx \frac{d s_x}{d x}\frac{{\rm disc}_{\rm an}\:C_0^C(s_x)}{(s_x-s-i\epsilon)(s_x-s_0)^2},
\end{align}
with $s_x(x)=4\mk^2\: x +(1-x) s_+$ and $s_+=0.800$~GeV$^2$ from Eq.~\eqref{eq:triangle-singularity}. The subtraction point for the loop C is $s_0=(M_{D_{s1}}-M_{D_s})^2$.
We fix the subtraction constant $\beta_A$ to the value of the scalar triangle loop at $t=0$, $\beta_A=C_0^A(0)=-0.426$~GeV$^{-2}$, computed from the Feynman-parameter representation of Eq.~\eqref{eq:c0}, and Eq.~\eqref{eq:C0A} then gives a dispersive way of evaluating the same scalar triangle loop. For diagram (C), we match the twice-subtracted representation in Eq.~\eqref{eq:C0C} to the value and first derivative of the UV convergent scalar triangle integral at $s=s_0$. This fixes 
\begin{align}
	\alpha_C&=C_0^C(s_0)=-2.144~{\rm GeV}^{-2},\notag\\
	\beta_C&=\left.\frac{dC_0^C}{ds}\right|_{s=s_0}=-1.761~{\rm GeV}^{-4},
\end{align}
as described in~\ref{app:three-point}.
The expressions of the discontinuity ${\rm disc}\: C_0^A$, ${\rm disc}\: C_0^C$, and
${\rm disc}_{\rm an}\: C_0^C$ are given by Eq.~\eqref{eq:discC0} and Eq.~\eqref{eq:discA} with the corresponding masses substituted.

The partial-wave projection for the amplitude ${\cal M}_{i,\lambda}(s,t,u)$ reads
\begin{align}\label{eq:pwa}
	{\cal M}_i^{\ell}(s)={}& 
	\frac{2\pi { Y}_{\bar{\ell}}^0(\hat{\mathrm{\mathbf{z}}})}{2J+1}\sum_{\substack{\lambda, m}}\int dz_s\: { Y}_\ell^m(z_s)^*
	\notag\\
	&\times(m 0 m|\ell S J)(0 \lambda m|\bar{\ell}\bar{S}J)\: {\cal M}_{i,\lambda}(s,t,u),
\end{align}
with $i=A, B$ and $C$. Further, the $(m s j |\ell S J)$ are the Clebsch-Gordan coefficients for the coupling of orbital angular momentum $\ell$ and spin $S$ to the total angular momentum $J$, with $m, s$ and $j$ the corresponding third components, and ${ Y}_l^m(z_s)$ are the spherical harmonics.
Here, $\ell,S$ and $\bar \ell,\bar S$ denote the quantum numbers of the $\pi^+\pi^-$ and $D_{s1}(2460)D_{s}$ systems, respectively. The following partial waves are considered,
\begin{align}\label{eq:pwabasis}
	&S\text{-wave, }{\cal M}^0:\: J=0,\ell=S=0,\bar{\ell}=\bar{S}=1,
	\notag\\
	&D\text{-wave, }{\cal M}^{D1}:\: J=\ell=2,S=0,\bar{\ell}=\bar{S}=1,\notag\\
	&\phantom{xxxxxxx}{\cal M}^{D3}:\: J=\ell=2,S=0,\bar{\ell}=3,\bar{S}=1.
\end{align}

Since the lightest tensor meson $f_2(1270)$ is far away from the region of interest, only the $S$-wave $\pi\pi$ FSI effect is taken into account in our calculation.
We then have the amplitude ${\cal M}_{i,\lambda}(s, t, u)$ projected onto the $\pi\pi$ $S$-wave,
\begin{equation}\label{eq:Swave}
	{\cal M}_i^0(s)=-\frac12\int_{-1}^{1}d z_s\: {\cal M}_{i,\lambda=0}(s, t, u).
\end{equation}
For $\lambda=0$ the contractions with the polarization vector read $p_1\cdot\epsilon_0=Q(s)$ and
\begin{align}\label{eq:Qdef}
	p_{2,3}\cdot\epsilon_0&=Q(s)\left[-\frac12\pm\frac{(\mdse^2-\mds^2+s)(t-u)}{2\lambda(s,\mdse^2,\mds^2)}\right],\notag\\
	Q(s)&=-\frac{\sqrt{s_C-s}\sqrt{s_E-s}}{2\mdse},
\end{align}
with $s_C=(\mdse-\mds)^2$ and $s_E=(\mdse+\mds)^2$. Every $S$-wave projection is thus proportional to the kinematic factor $Q(s)$, and we define the reduced amplitudes $L_i(s)$ via
\begin{equation}\label{eq:reduced}
	{\cal M}_i^0(s)=Q(s)\,L_i(s).
\end{equation}
Since $Q(s)$ has its own branch points at $s_C$ and $s_E$, which are unrelated to the $\pi\pi$ rescattering, the dispersion relation is written for $L_i(s)$ instead of ${\cal M}_i^0(s)$, and $Q(s)$ is restored afterwards.

The $S$-wave full amplitude ${\tilde{\cal M}}^0$ can be reconstructed in the dispersion relation form via the solution of the single-channel
inhomogeneous Omn\`{e}s problem as~\cite{Kang:2013jaa,Baru:2020ywb}
\begin{align}\label{eq:fullS}
	&{\tilde{\cal M}}^0(\alpha,\beta_A,\beta_C, s)=Q(s)\bigg\{L_A(\beta_A, s)+L_B(s)\notag\\
	&\phantom{xx}+L_C(\beta_C, s)+\Omega_0(s)\bigg[\alpha\: (-2 g_0)\notag\\
	&\phantom{xxxx}\quad + \frac{s}{\pi}\int_{4\mpi^2}^\infty ds^\prime \frac{\sin\delta(s^\prime)\: L_A(\beta_A, s^\prime)}{|\Omega_0(s^\prime)|(s^\prime-s-i\epsilon)s^\prime}\notag\\
	&\phantom{xxxx}\quad + \frac{s}{\pi}\int_{4\mpi^2}^\infty ds^\prime \frac{\sin\delta(s^\prime)\: L_B(s^\prime)}{|\Omega_0(s^\prime)|(s^\prime-s-i\epsilon)s^\prime}\notag\\
	&\phantom{xxxx}\quad + \frac{s}{\pi}\int_{4\mpi^2}^\infty ds^\prime \frac{\sin\delta(s^\prime)\: L_C(\beta_C,s^\prime)}{|\Omega_0(s^\prime)|(s^\prime-s-i\epsilon)s^\prime}\bigg]\bigg\},
\end{align}
where $\Omega_0(s)$ is the isoscalar $S$-wave single-channel Omn\`{e}s function, 
which can be expressed in terms of the $\pi\pi$ isoscalar $S$-wave phase shift $\delta_0^0$,
\begin{equation}\label{eq:omnes}
	\Omega_0(s)=\exp\left(\frac{s}{\pi}\int_{4M_\pi^2}^{\infty}\frac{d s^\prime}{s^\prime}\frac{\delta_0^0(s^\prime)}{s^\prime-s-i 0}\right).
\end{equation}
A description of the scalar isoscalar $\pi\pi$ scattering phase shift $\delta_0^0$ can be found in Ref.~\cite{Tang:2023yls}, which uses the parameterization in Ref.~\cite{Garcia-Martin:2011iqs} and matching procedure in Ref.~\cite{Moussallam:1999aq}.
In the normalization of Eq.~\eqref{eq:reduced}, the subtraction term is the constant $-2g_0\alpha$, which contains the renormalized contribution of diagram~(D) in Fig.~\ref{fig:decay}. 
In the numerical evaluation, the dispersion integrals over $s^\prime$ in Eq.~\eqref{eq:fullS} are truncated at $s_{\max}=3~{\rm GeV}^2$.
Note that such once-subtracted dispersion relations were originally written for the crossed-channel reaction $D_{s1}D_{s}\to \pi\pi$ to account for the $\pi\pi$ two-body final-state rescattering.
One needs to analytically continue it to the physical realm of the decay process $D_{s1}\to D_{s}\pi\pi$, as explained 
in detail in Refs.~\cite{NiecknigPhD2016,SebastianPhD2013,Niecknig:2012sj,Colangelo:2018jxw,Stamen:2022eda}.
However, the continuation is not straightforward due to the presence of the crossed-channel discontinuity and non-trivial behavior of the function $\kappa_s(s)$ defined in Eq.~\eqref{eq:kappa}. A naive angular integration in Eq.~\eqref{eq:Swave} risks crossing the crossed-channel branch cut when $\mdse > \mds+2\mpi$, signaling the onset of a physically accessible three-body cut. 
To avoid this, a deformation of the integration path is mandatory. The detailed implementation of these deformed partial wave integrations is given in \ref{app:deformpw}.

Adding the two remaining $D$-wave contributions to the $S$ wave, the full amplitude for the decay $D_{s1}\to D_s\pi\pi$ is given by
\begin{align}\label{eq:fullamp}
	&\tilde{\cal M}_{\lambda}(\alpha,\beta_A, \beta_C,s,t,u)=\notag\\
	&\phantom{xx}+2\sqrt{3\pi}(0 \lambda \lambda |1 1 0)\: \tilde{\cal M}^0(\alpha,\beta_A,\beta_C,s)\: Y_0^0(z_s)\notag\\
	&\phantom{xx}+\sum_{m=-2}^2 Y_2^m(z_s)\bigg[2\sqrt{3\pi} (0 \lambda m |1 1 2)\: \notag\\
	&\phantom{xx}\quad\times\bigg({\cal M}_A^{D1}(\beta_A,s)+{\cal M}_B^{D1}(s)+{\cal M}_C^{D1}(\beta_C,s)\bigg)\notag\\
	&\phantom{xx}\quad+2\sqrt{7\pi}(0 \lambda m |3 1 2)\:\notag\\
	&\phantom{xx}\quad\times\bigg( {\cal M}_A^{D3}(\beta_A,s)+{\cal M}_B^{D3}(s)+{\cal M}_C^{D3}(\beta_C,s)\bigg)\bigg].
\end{align}
The double differential partial width distribution of $D_{s1}(2460)^+\to D_s^+\pi^-\pi^+$ as a function of the invariant masses $m_{\pi^+\pi^-}$ and $m_{D^+_s\pi^+}$ follows as 
\begin{equation}\label{eq:doublediff}
	\frac{d^2 \Gamma}{d m_{\pi^+\pi^-} d m_{D_s^+\pi^+}}=\frac1{(2\pi)^3}\frac{ m_{\pi^+\pi^-} m_{D_s^+\pi^+}}{8 \mdse^3}\frac13\sum_\lambda |\tilde{\cal M}_{\lambda}|^2,
\end{equation}
where $m_{\pi^+\pi^-}^2=s$ and $m_{D_s^+\pi^+}^2=u$ in our notation, see Eq.~\eqref{eq:mandels}. The two-particle invariant mass distributions, used for fitting the LHCb data in Ref.~\cite{LHCb:2024iuo}, are obtained by integrating Eq.~\eqref{eq:doublediff} over one of the invariant masses within the kinematic limits.

\begin{figure*}[htbp]
	\centering
	\includegraphics[width=0.49\textwidth]{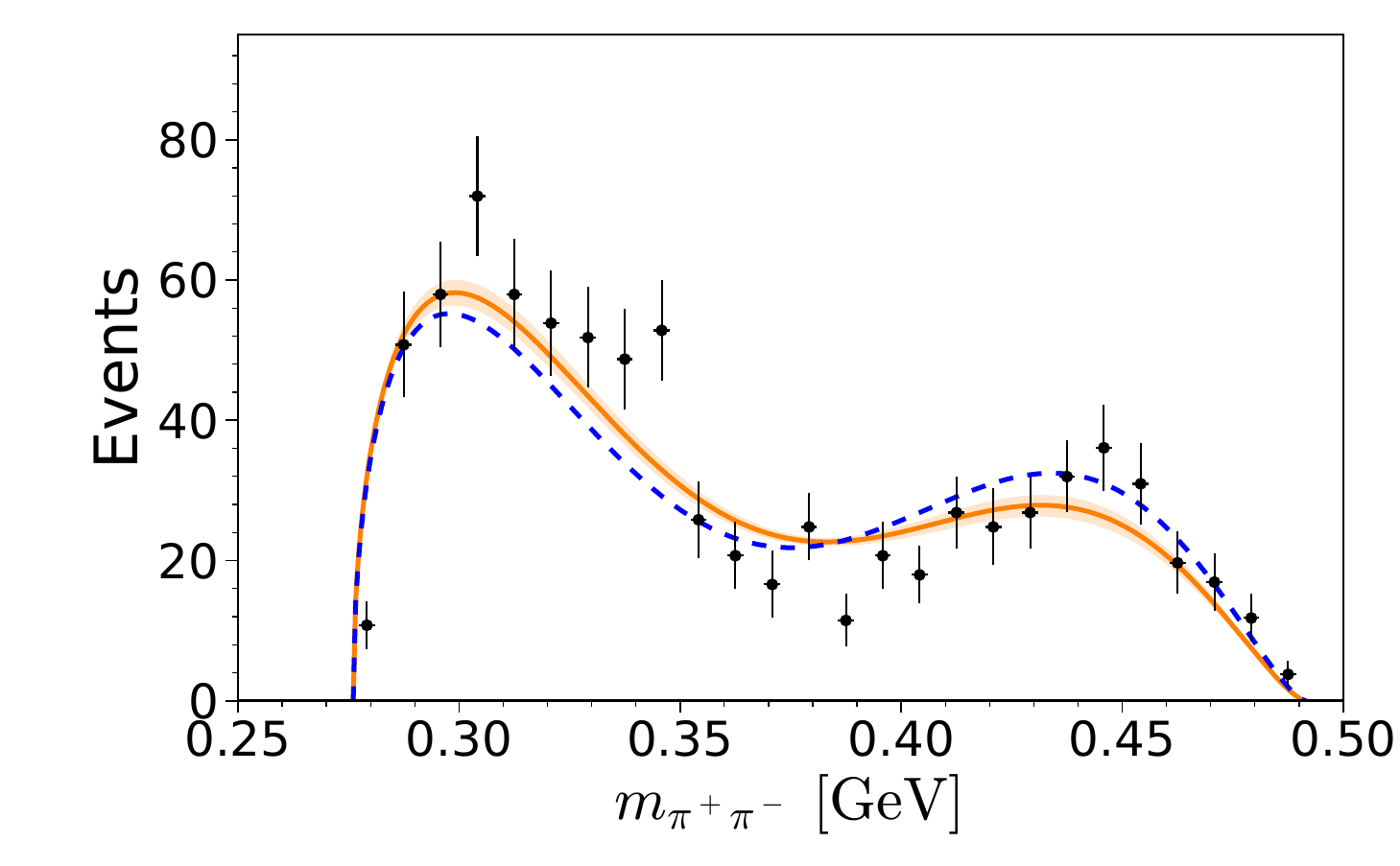}\hspace*{0.01\textwidth}
    \includegraphics[width=0.48\textwidth]{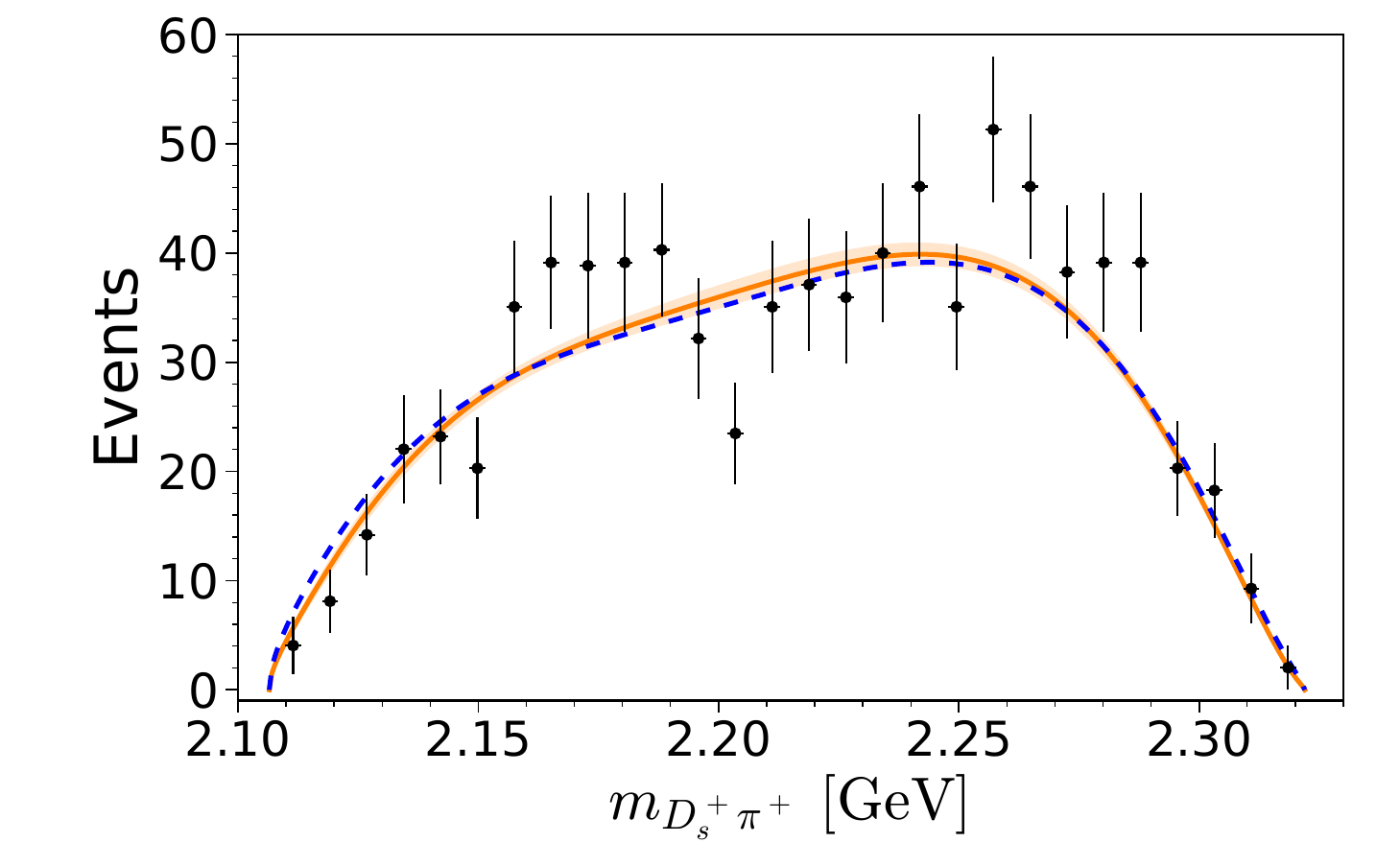}\\
	\includegraphics[width=0.48\textwidth]{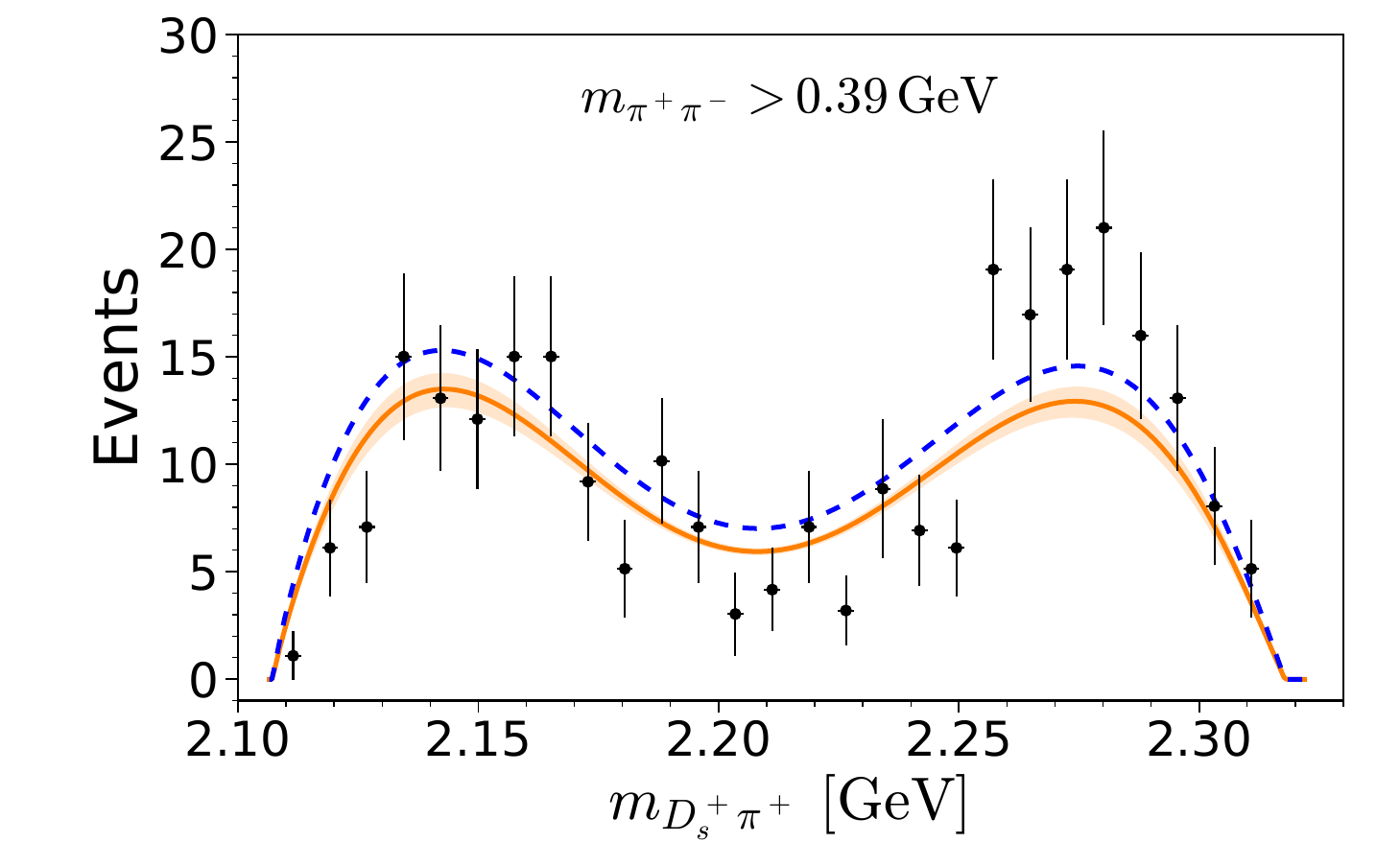}
	\caption{ \label{fig:2pi}Invariant mass distributions of $\pi^+\pi^-$ and $D_s^+\pi^+$ in the $D_{s1}(2460)^+\to D_s^+\pi^+\pi^-$ decay compared with the LHCb data~\cite{LHCb:2024iuo}.
	The full $\pi^+\pi^-$ (upper left) and $D_s^+\pi^+$ (upper right) spectra are fitted together with the measured partial-width ratio. The lower panel shows the prediction for $m_{\pi^+\pi^-}>0.39$~GeV. The orange solid curves show the results from the best fit and the bands correspond to the $1\sigma$ uncertainty propagated from the statistical errors of data. The blue dashed curves are obtained using the NLO potential $V$ in diagram~(A) instead of the unitarized amplitude $T$ while keeping all parameters fixed from the best fit.}
\end{figure*}
\begin{figure*}[htbp]
	\centering
	\includegraphics[width=0.49\textwidth]{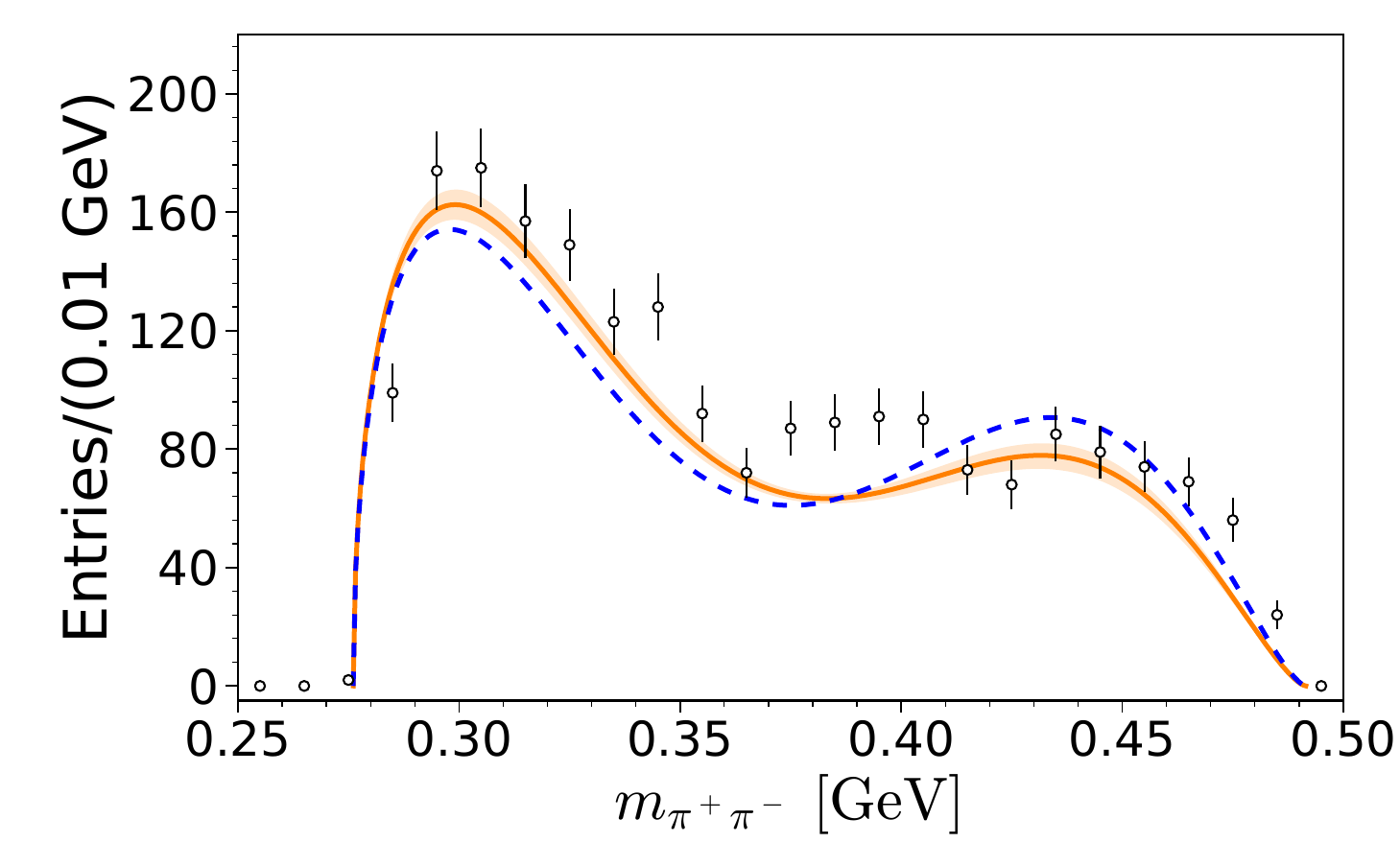}\hfill 
    \includegraphics[width=0.48\textwidth]{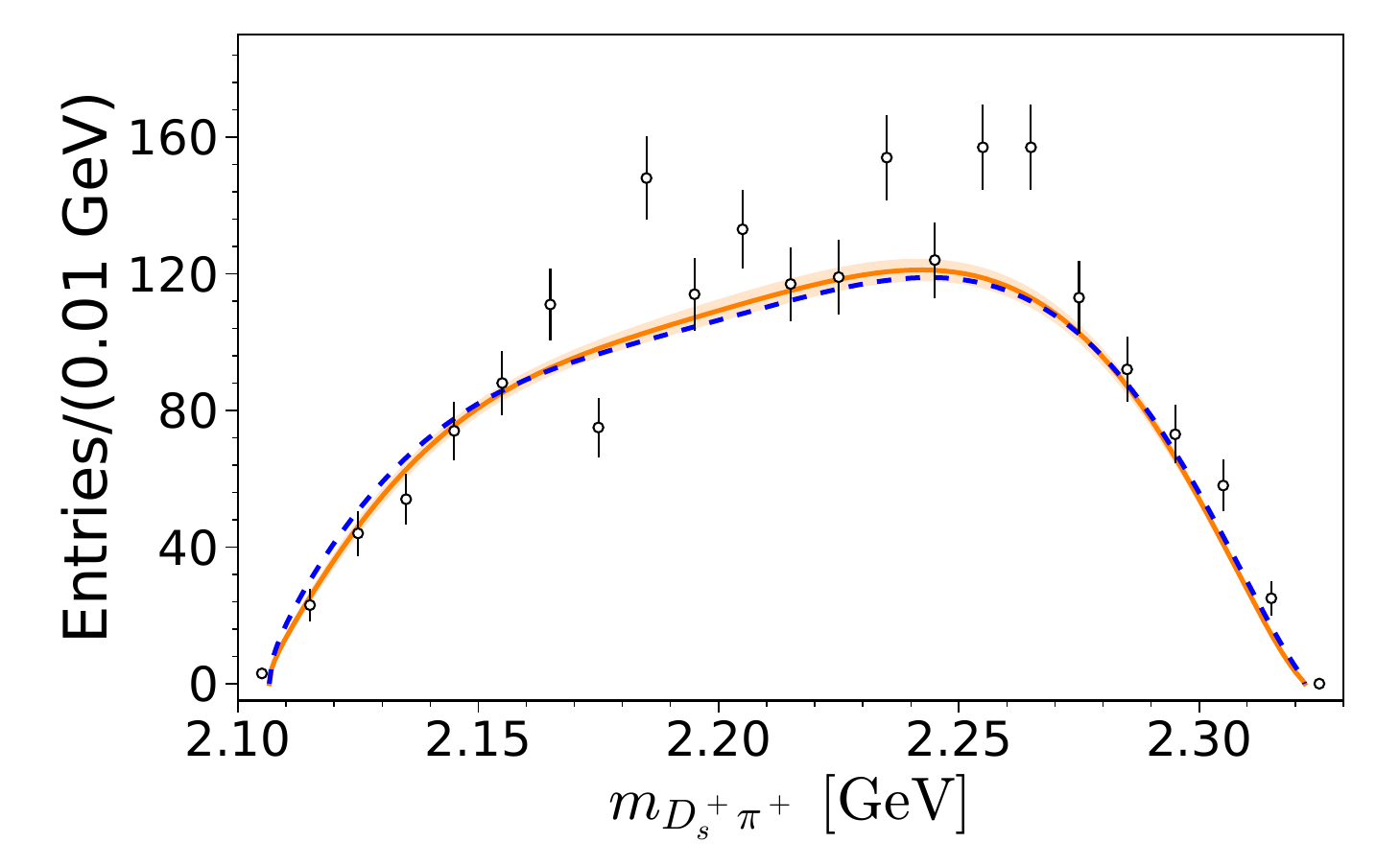}\\
    \includegraphics[width=0.48\textwidth]{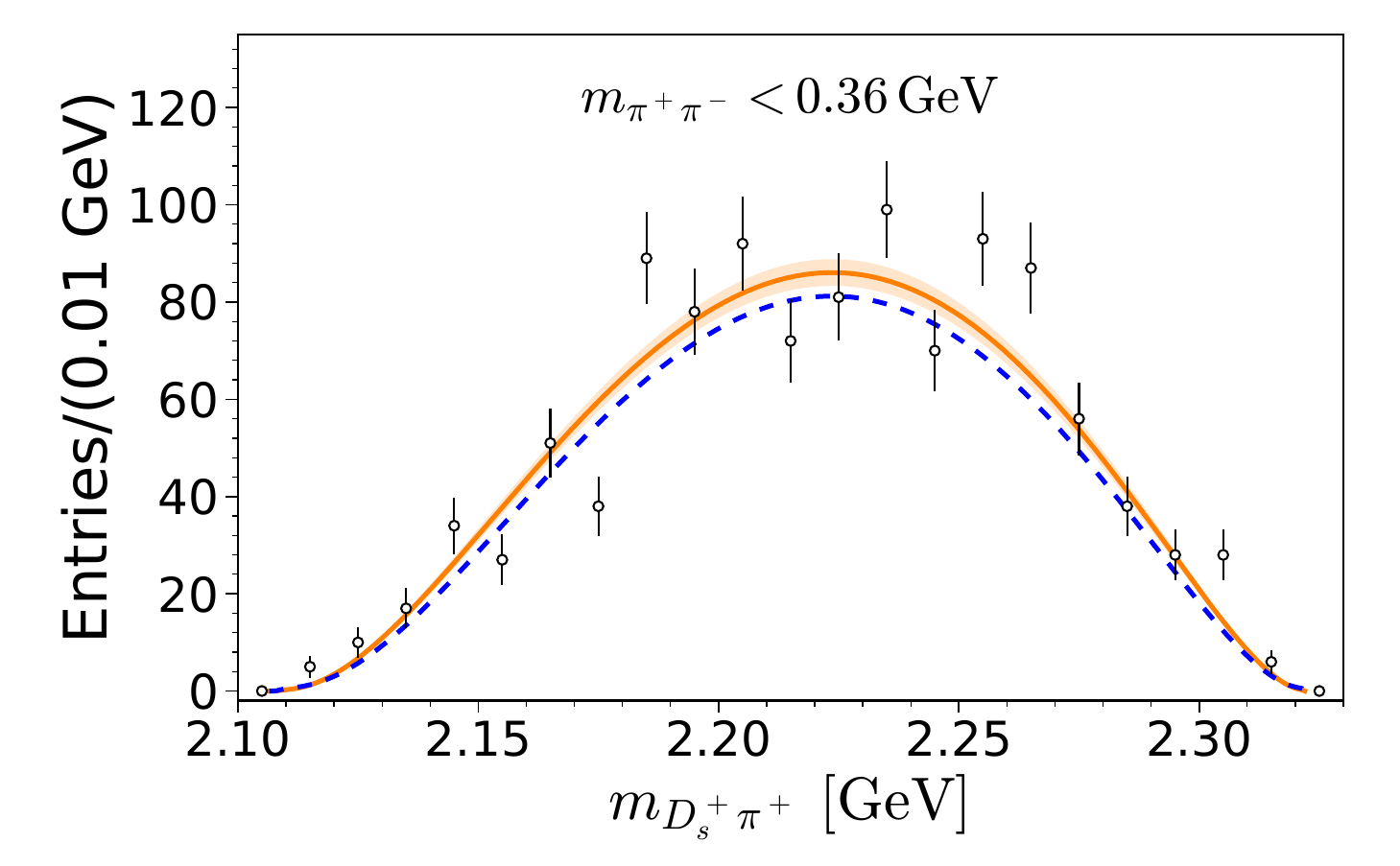}\hfill 
	\includegraphics[width=0.48\textwidth]{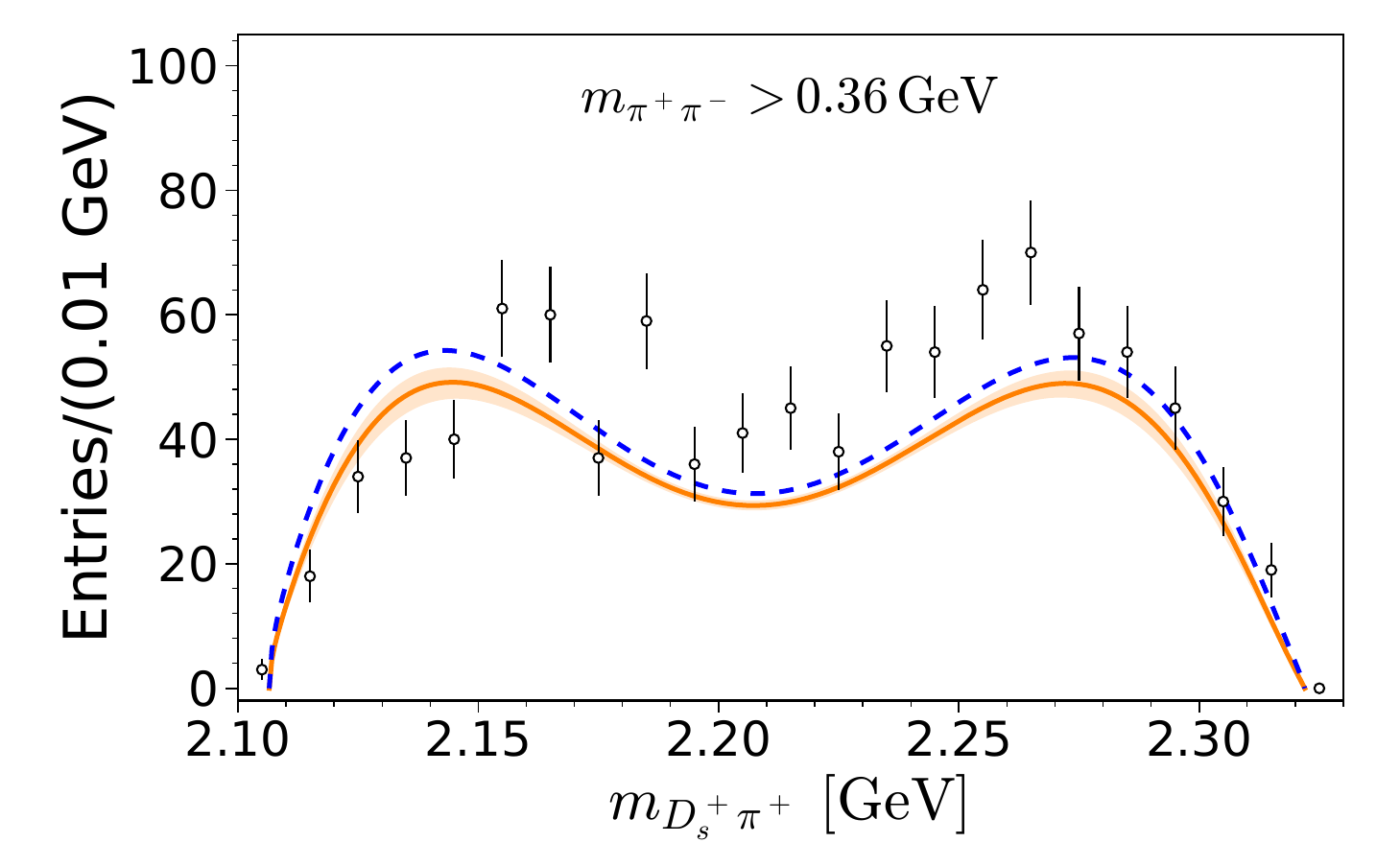}\\
	\includegraphics[width=0.48\textwidth]{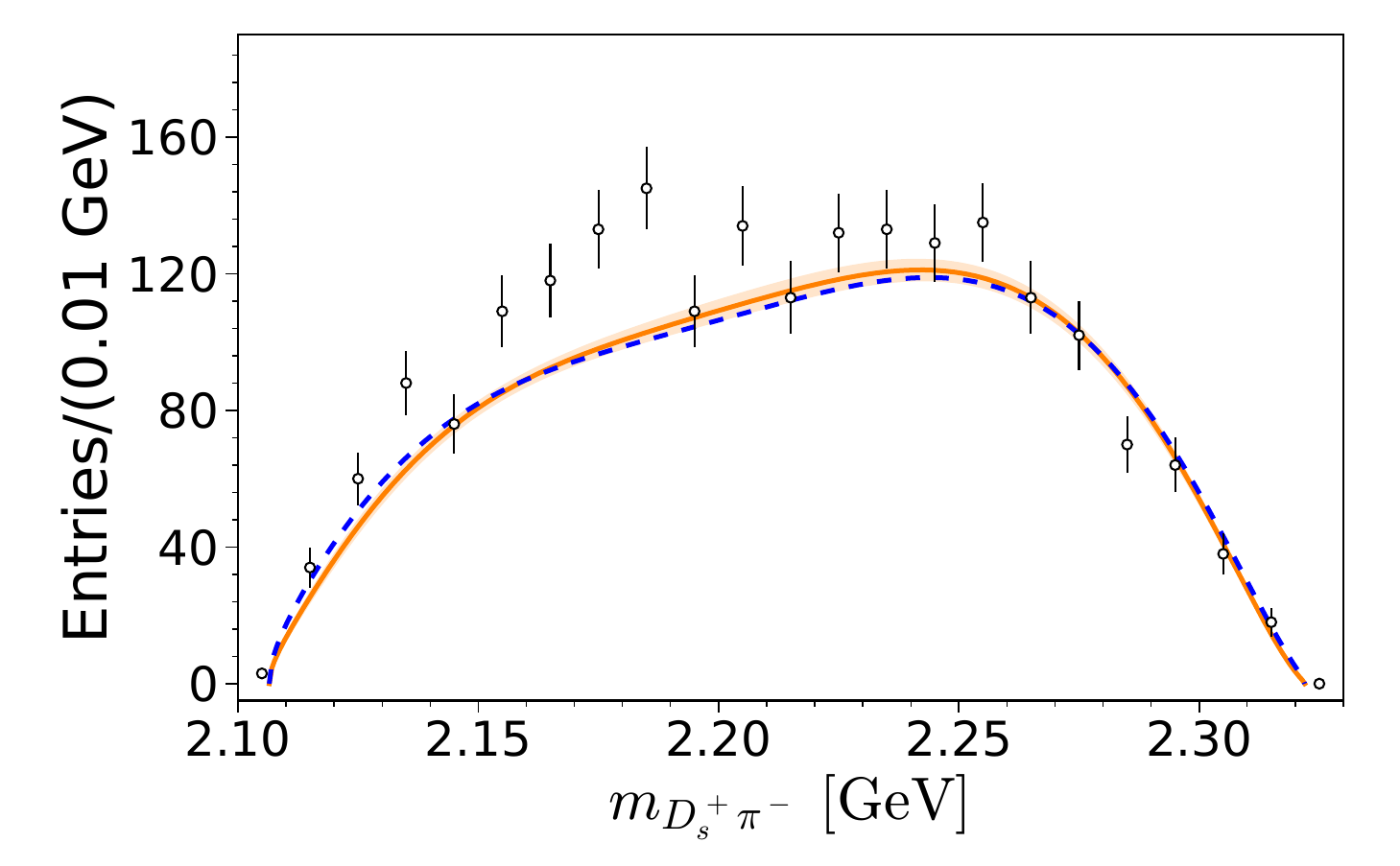}
	\caption{ \label{fig:2pinew}Comparison of our results with the latest LHCb muon-tagging data (open circles)~\cite{LHCb:2026wks} of various invariant mass distributions for the $D_{s1}(2460)\to D_s^+\pi^+\pi^-$ decay ($\pi^+\pi^-$, $D_s^+\pi^+$, $D_s^+\pi^+$ for $m_{\pi^+\pi^-}<0.36$~GeV, $D_s^+\pi^+$ for $m_{\pi^+\pi^-}>0.36$~GeV, and $D_s^+\pi^-$, respectively). An overall normalization factor is fixed by scaling the  $\pi^+\pi^-$ and $D_s^+\pi^+$ invariant mass spectra to the new data, and the remaining distributions ($D_s^+\pi^+$ spectra for $m_{\pi^+\pi^-}>0.36$~GeV and $<0.36$~GeV, as well as $D_s^+\pi^-$) are predictions with the same factor. The notation follows that of Fig.~\ref{fig:2pi}. }
\end{figure*}

\begin{figure}[htbp]
	\centering
	\includegraphics[width=0.48\textwidth]{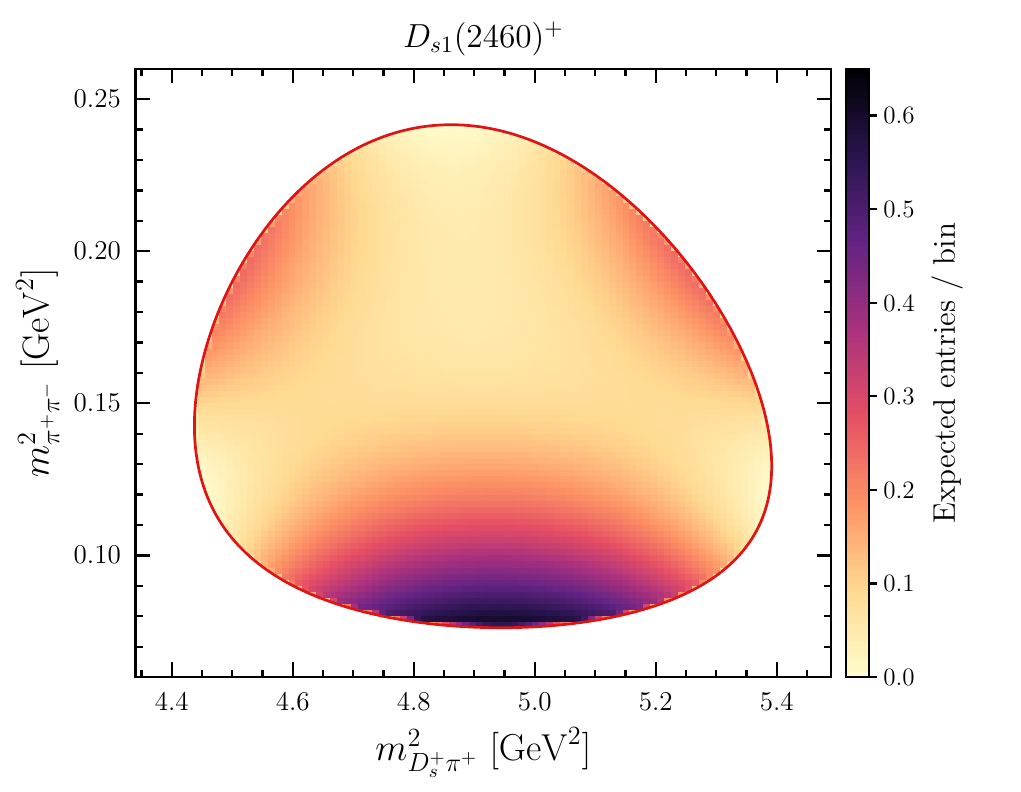}
	\caption{ \label{fig:dalitz}Predicted Dalitz distribution for $D_{s1}(2460)^+ \to D_s^+ \pi^+ \pi^-$ from the fit shown in Fig.~\ref{fig:2pi}. The color scale gives the expected number of events per bin on a $100 \times 100$ grid, normalized to a total of 784 events over the physical region.
    }
\end{figure}

We fit the full $\pi^+\pi^-$ and the full $D_s^+\pi^+$ invariant mass distributions measured by the LHCb Collaboration~\cite{LHCb:2024iuo}, with 26 and 28 bins, respectively. The $D_s^+\pi^+$ distribution with $M_{\pi^+\pi^-}>0.39$~GeV is not included in the fit separately and is predicted.
The fit is performed using the \texttt{MINUIT} algorithm~\cite{James:1975dr} with the \texttt{NativeMinuit.jl} package~\cite{guo2026nativeminuit}. 
With $\beta_A$ and $\beta_C$ fixed as described above, the fit parameters are the subtraction constant $\alpha$ in Eq.~\eqref{eq:fullS} and the total number of events ${\cal N}_{\pi\pi}$.
The normalization, or equivalently the total even number ${\cal N}_{\pi\pi}$, is the other fit parameter and is common to the two full distributions, which are projections of the same events. The number of events in the bin $i$ of each distribution is obtained by integrating over the bin,
\begin{equation}\label{eq:binyield}
	N_i^{\rm th}=\frac{{\cal N}_{\pi\pi}}{\Gamma}\int_{{\rm bin}\ i} d m\,\frac{d\Gamma}{d m},
\end{equation}
with $\Gamma$ the partial width of $D_{s1}(2460)^+\to D_s^+\pi^+\pi^-$ and $m$ the corresponding invariant mass. The ratio $R=\Gamma/\Gamma(D_{s1}(2460)^+\to D_s^{*+}\pi^0)$ measured by Belle, $R^{\rm exp}=0.14\pm0.04\pm0.02$~\cite{Belle:2003kup}, is included as a constraint, with $\Gamma(D_{s1}(2460)^+\to D_s^{*+}\pi^0)=111$~keV fixed to the UChPT prediction in the hadronic molecular picture~\cite{Fu:2021wde}. The minimized function is
\begin{equation}\label{eq:chisq}
	\chi^2=\sum_{i=1}^{54}\frac{\left(N_i^{\rm exp}-N_i^{\rm th}\right)^2}{\sigma_i^2}+\frac{\left(R-R^{\rm exp}\right)^2}{\sigma_R^2},
\end{equation}
where $N_i^{\rm exp}$ and $\sigma_i$ denote the measured yield and its uncertainty in bin $i$, respectively, and $\sigma_R=\sqrt{0.04^2+0.02^2}$.
The uncertainties of the parameters correspond to $\Delta\chi^2=1$. The bands in Figs.~\ref{fig:2pi} and~\ref{fig:2pinew} show the $1\sigma$ uncertainty propagated from the data.
The fitted $\pi^+\pi^-$ and $D_s^+\pi^+$ invariant mass distributions are shown in Fig.~\ref{fig:2pi}, with $\chi^2/{\rm d.o.f.}=1.81$ for the best solution.
The fit results are given in Table~\ref{tab:bestsol}.
In Fig.~\ref{fig:2pinew}, we also show a comparison of our best fit results with the latest LHCb measurements~\cite{LHCb:2026wks} using $B$-meson decay events tagged by an accompanying muon from the $B$ decay chain. 

\begin{table}[t]
    \centering
    \caption{Fit results for the two decays. The subtraction constant $\alpha$ and the total number of events ${\cal N}$ are fitted, and their uncertainties correspond to $\Delta\chi^2=1$. The subtraction constants of the triangle loop functions are fixed (see text). 
    \label{tab:bestsol}}
    \renewcommand{\arraystretch}{1.35}
    \begin{tabular}{lcc}
    \hline
        \hline
        & $D_{s1}(2460)^+$ & $D_{s1}(2536)^+$ \\
        \hline
        \multicolumn{3}{l}{Fit parameters} \\
        $\alpha$ & ${0.520^{+0.020}_{-0.021}}$ & ${-3.76^{+0.53}_{-0.63}}$ \\
        ${\cal N}$ & ${784\pm20}$ & ${1017\pm23}$ \\
        \hline
        \multicolumn{3}{l}{Fixed inputs} \\
        $\beta_A$ [GeV$^{-2}$] & $-0.43$ & $-0.50-0.09\,i$ \\
        $\alpha_C$ [GeV$^{-2}$] & $-2.14$ & $-2.96-1.48\,i$ \\
        $\beta_C$ [GeV$^{-4}$] & $-1.76$ & $-2.32-3.82\,i$ \\
        \hline
        \multicolumn{3}{l}{Results} \\
        $\Gamma(D_s^+\pi^+\pi^-)$ [keV] & $13.0\pm0.3$ & $7.0^{+1.8}_{-1.3}$ \\
        $\chi^2/{\rm d.o.f.}$ & $1.81$ & $2.73$ \\
        \hline
        \hline
    \end{tabular}
\end{table}

To clarify the role of the nonperturbative isovector
rescattering, we compare the full results with those
obtained by replacing the unitarized $DK$-$D_s\pi$
amplitude $T$ in diagram~(A) with the corresponding
NLO potential $V$. This treatment retains only the
perturbative contribution to the isovector transition
amplitude, in contrast to the full resummation of
coupled-channel rescattering effects. It is also
closely related to the perturbative treatment
adopted in our previous study~\cite{Tang:2023yls}.
The corresponding results are shown by the blue
dashed curves in Fig.~\ref{fig:2pi} and Fig.~\ref{fig:2pinew}. Their comparison with
the full results illustrates the impact of
nonperturbative $DK$-$D_s\pi$ rescattering on the
invariant-mass distributions. The effect is moderate, and
the most visible change occurs in the $\pi^+\pi^-$ invariant-mass distribution, where the relative height of the two peaks is modified.
In particular, one finds that the change in the $D_s^+\pi^+$ line shape is tiny.

As predicted in our previous investigation~\cite{Tang:2023yls}, the observed two-peak structure in both the 
$\pi^+\pi^-$ and $D_s^+\pi^+$ mass distributions is well described by the $S$-wave $D^*K$ molecular
scenario of the $D_{s1}(2460)$, incorporating the $\pi\pi$ FSI in the decay $D_{s1}(2460)\to D_s\pi\pi$.
The Dalitz distribution generated by the dynamics under study is shown in Fig.~\ref{fig:dalitz}, exhibiting good agreement with the experimental measurement reported in Ref.~\cite{LHCb:2024iuo}. 
The  partial decay width for the $D_{s1}(2460)^+ \to D_s^+\pi^+\pi^-$ is calculated to be $(13.0\pm0.3)\,{\rm keV}$, and correspondingly,
\begin{equation}
    \frac{\Gamma\left(D_{s 1}(2460)^{+} \rightarrow D_s^{+} \pi^{+} \pi^{-} \right)}{\Gamma\left(D_{s 1}(2460)^{+} \rightarrow D_s^{*+} \pi^0\right)}= 0.12\pm0.02 , 
\end{equation}
where we have used $\Gamma(D_{s1}(2460)^{+} \to D_s^{*+} \pi^{0}) = (111\pm15)\,{\rm keV}$ from the UChPT prediction in the hadronic molecular picture~\cite{Fu:2021wde}. This result is consistent with the Belle measurement, $0.14 \pm 0.04 \pm 0.02$~\cite{Belle:2003kup}, which enters the fit as a constraint as mentioned above.

\section{$D_{s1}(2536)^+ \to D_s^+\pi^+\pi^-$}
\label{sec:prediction}

In this section, we investigate the decay $D_{s1}(2536)^+$ into $D_s^+\pi^+\pi^-$,
exploring whether the $\pi\pi$ invariant mass distribution exhibits a behavior distinct from that observed in the decay $D_{s1}(2460)^+ \to D_s^+\pi^+\pi^-$.
In fact, we have expected in Ref.~\cite{Tang:2023yls} that with a compact initial state such as the $D_{s1}(2536)$, the $\pi\pi$ invariant mass distribution should exhibit a single bump. The invariant mass spectra in this decay have also been studied in Refs.~\cite{Yang:2025dcg,Dias:2025izv}.

\begin{figure*}[htbp]
	\centering
	\includegraphics[width=\textwidth]{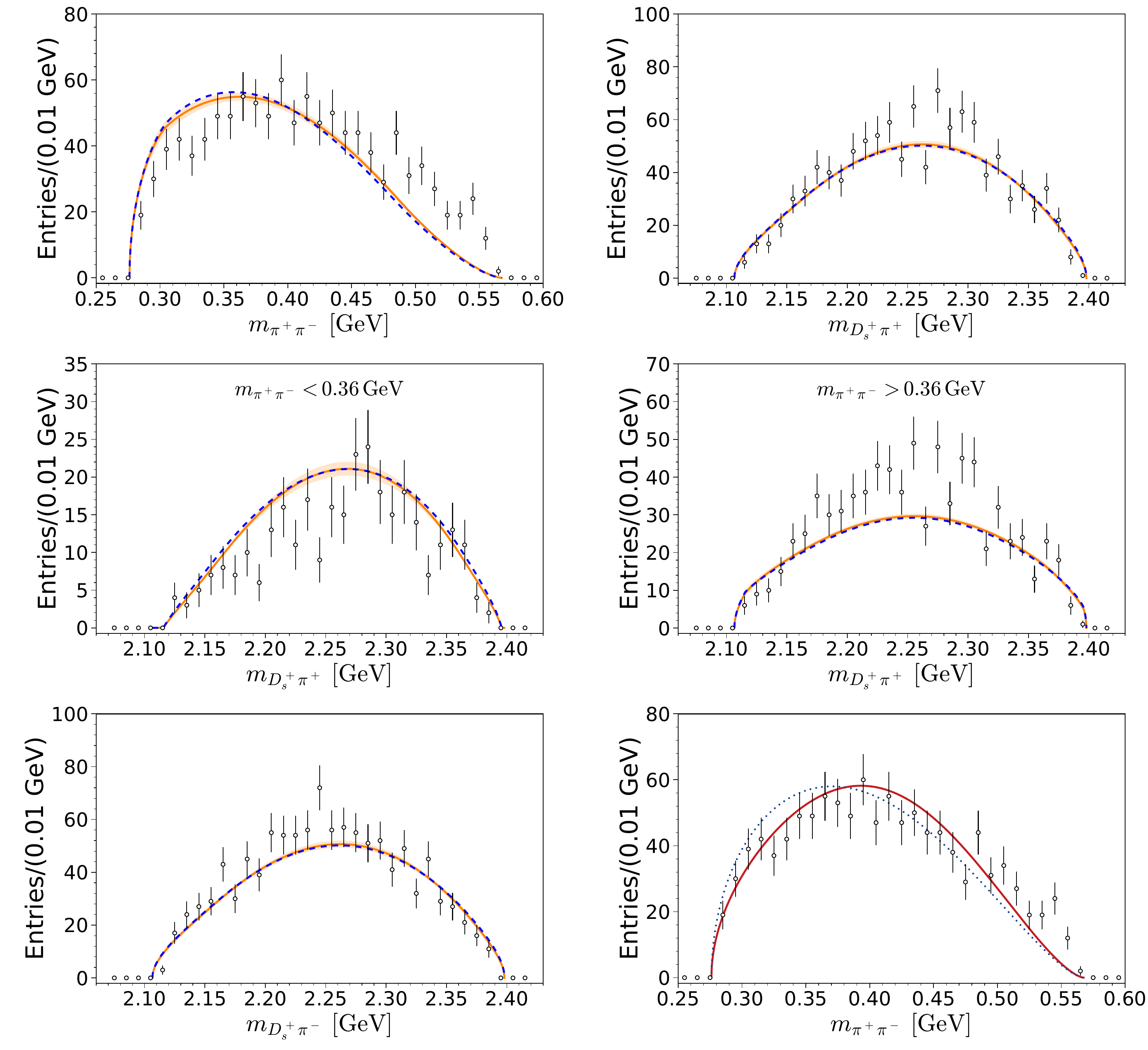}
	\caption{\label{fig:ds2536-full-spectra}Invariant mass distributions for $D_{s1}(2536)^+\to D_s^+\pi^+\pi^-$ compared with Fig.~10 of Ref.~\cite{LHCb:2026wks}. The top row shows the fitted $\pi^{+}\pi^{-}$ and $D^{+}_{s}\pi^{+}$ distributions. A decomposition of the $D^{+}_{s}\pi^{+}$ distribution into  $m_{\pi^{+}\pi^{-}}<0.36$ GeV and $m_{\pi^{+}\pi^{-}}>0.36$ GeV intervals without adjusting any parameters is shown in the middle row; and the lower left row shows the predicted $D^{+}_{s}\pi^{-}$ distribution. 
    All the notations are the same as in Fig.~\ref{fig:2pi} and Fig.~\ref{fig:2pinew}. 
    In addition, the lower-right panel compares the data with the predictions from the contact-term model with (red solid) and without (blue dotted) $\pi\pi$ FSI, for which only the overall normalization is adjusted.}
\end{figure*}

Even though the  $D_{s1}(2536)$ is mainly a compact state, it still couples to the $D^*K$ and thus the loops in diagrams~(A), (B) and (C) in the inset of Fig.~\ref{fig:decay} also contribute. The crucial difference compared with a molecular state is that in this case the coupling strength is much weaker~\cite{Guo:2017jvc}.
Following the procedure of Ref.~\cite{Guo:2020oqk}, we determine the $D$-wave contribution to $D_{s1}(2536)\to D^*K$ partial width from the decay of its tensor heavy-quark spin partner $D_{s2}^*(2573)$ using their partial widths~\cite{ParticleDataGroup:2026mpi,BESIII:2024qfi}.
It turns out that due to the centrifugal barrier suppression factor, only 0.24~MeV of the $D_{s1}(2536)\to D^*K$ partial width (0.61~MeV) is in $D$-wave. 
Consequently, about 0.37~MeV of the partial width is in $S$-wave, and  the $S$-wave coupling constant, as defined in Eq.~\eqref{eq:Ds1D*K}, is about $g_0=0.61$~GeV, which is one order of magnitude smaller than the value for the $D_{s1}(2460)D^*K$ coupling given in Eq.~\eqref{eq:g0_2460}.
Here, we neglect the $D$-wave coupling, which is of higher order in the chiral expansion, and consider only this $S$-wave one. Then the whole framework for calculating the $D_{s1}(2460)\to D_s^+\pi^+\pi^-$ can be used for the decay of the $D_{s1}(2536)$.
Because the $D_{s1}(2536)$ lies above the $D^*K$ threshold, the triangle integrals are evaluated from Eq.~\eqref{eq:c0} with $\mdse^2+i\epsilon$, and the subtraction constants $\beta_A$, $\alpha_C$, and $\beta_C$ become complex, which are fixed with the same procedure as before.
The LHCb measured $D_s^+\pi^+$ and $\pi^+\pi^-$ invariant mass distributions~\cite{LHCb:2026wks} are again fitted with the contact term coupling $\alpha$ and the total number of events.
The results are given in Table~\ref{tab:bestsol} and the first row of Fig.~\ref{fig:ds2536-full-spectra}. 
For comparison, we also calculate a decomposition of the $D_s^+\pi^+$ invariant mass distribution into the regions $m_{\pi^+\pi^-}<0.36$~GeV and $m_{\pi^+\pi^-}>0.36$~GeV, shown in the middle row of Fig.~\ref{fig:ds2536-full-spectra}, as well as the $D_s^+\pi^-$ invariant mass distribution, shown in the lower left panel. These distributions are not included in the fit and are predictions with the parameters fixed from the best fit.
In all these panels, the results obtained with the unitarized amplitude $T$ and with the NLO potential $V$ in diagram (A) are hardly distinguishable.
In the lower right panel, we further compare the $\pi^+\pi^-$ invariant mass distribution data~\cite{LHCb:2026wks} with a simple model, in which the decay proceeds only through the contact term, with (red solid) and without (blue dashed) the $S$-wave $\pi\pi$ FSI given by the Omn\`{e}s function in Eq.~\eqref{eq:omnes}; here only the overall normalization is adjusted to the data.
Both curves exhibit a single broad bump, and the $\pi\pi$ FSI shifts its maximum to a higher invariant mass, leading to a good agreement with the data.
Comparing with the top left panel, one sees that the $D^*K$-loop contributions tends to enhance the lower end of the  dipion invariant mass distribution.
In any case, the single-bump structure, in sharp contrast to the double-bump structure in $D_{s1}(2460)^+\to D_s^+\pi^+\pi^-$, comes out as predicted in Ref.~\cite{Tang:2023yls} for a compact initial state.

\begin{figure}[htbp]
    \centering
    \includegraphics[width=\columnwidth]{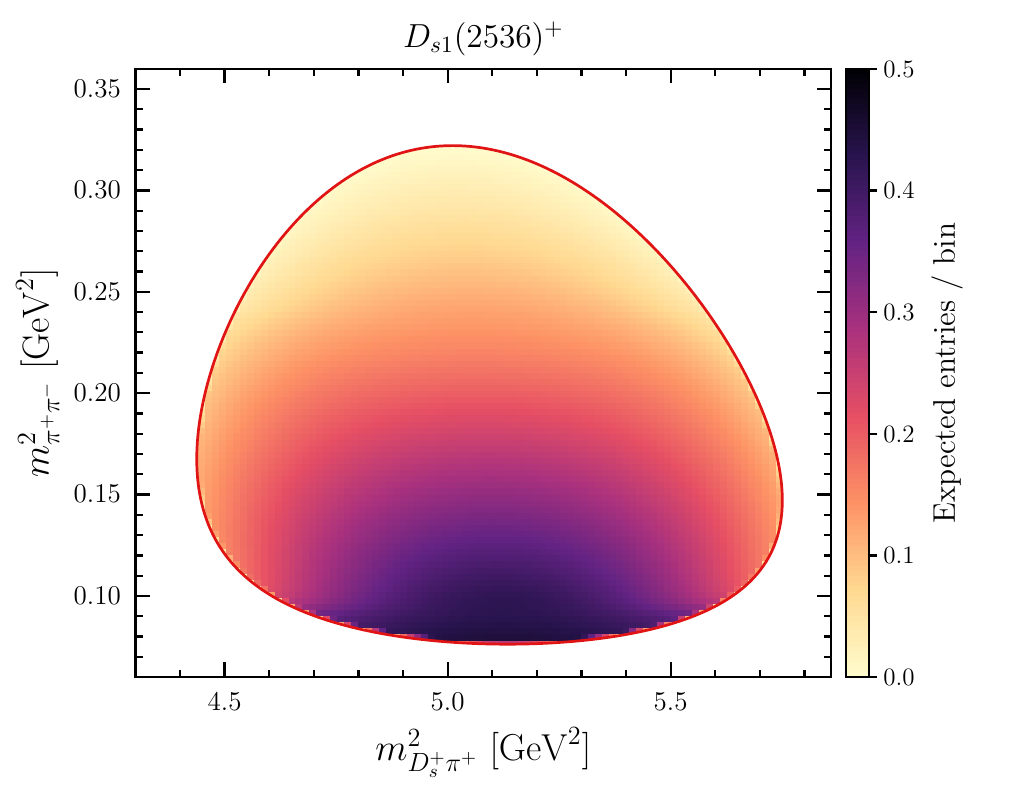}
    \caption{Predicted Dalitz distribution for $D_{s1}(2536)^+\to D_s^+\pi^+\pi^-$ from the fit in Fig.~\ref{fig:ds2536-full-spectra}. The color scale gives the expected number of events per bin on a $100\times100$ grid, normalized to 1017 events over the physical region.
    }
    \label{fig:ds2536-dalitz}
\end{figure}

We also show the predicted Dalitz distribution in Fig.~\ref{fig:ds2536-dalitz}. 

\section{Summary  and outlook}
\label{sec:summary}

We have updated the results for the pole content in the isovector $S$-wave $D_s\pi$-$DK$ amplitude in UChPT at NLO, which was first predicted in Ref.~\cite{Guo:2009ct}, using LECs determined in Ref.~\cite{Liu:2012zya}. 
We find poles at about $2221-i\,169$~MeV on the $(-,-)$ sheet and about $2454-i\,267$~MeV on the $(-,+)$ sheet (central values in Table~\ref{tab:poles}), which are shadow poles producing a single structure. 
The pole positions are distinct from the Breit-Wigner parameters of the $T_{c\bar s}(2327)$.
The scattering amplitudes are smooth around $2.327$~GeV and exhibit a cusp at the $DK$ threshold, above the $D_s\pi$ mass range accessible in the $D_{s1}(2460)$ decay. We also give the pole positions of the spin and bottom partners obtained using heavy-quark spin and flavor symmetries.

We incorporated the isovector $DK\to D_s\pi$ transition with the UChPT amplitude and the isoscalar $S$-wave $\pi\pi$ FSI in a dispersive framework for the decay $D_{s1}(2460)^+\to D_s^+\pi^+\pi^-$.
The decay receives crucial contributions from diagrams with $D^*K$ coupled to the $D_{s1}(2460)$, which is a consequence the $D^*K$ molecular nature of the $D_{s1}(2460)$. The fit to the LHCb measured $\pi^+\pi^-$ and $D_s^+\pi^-$ invariant mass spectra~\cite{LHCb:2024iuo}, constrained by the Belle partial-width ratio~\cite{Belle:2003kup}, gives a partial width of $(13.0\pm0.3)$~keV.
The calculation reproduces the two peaks in the $\pi^+\pi^-$ spectrum in the LHCb data, which was first predicted in Ref.~\cite{Tang:2023yls} as a smoking gun for the $D^*K$ molecular nature of the $D_{s1}(2460)$, and describes the $D_s^+\pi^+$ spectra, including the two-peak structure after the cut $m_{\pi^+\pi^-}>0.39$~GeV without introducing an additional $T_{c\bar s}(2327)$. 
The resulting line shapes also agree very well with the newer LHCb muon-tagged measurements~\cite{LHCb:2026wks}. Replacing the unitarized $DK\to D_s\pi$ amplitude by the NLO potential mainly changes the relative heights of the two dipion bumps and has little effect on the $D_s^+\pi^+$ line shape.

For $D_{s1}(2536)^+\to D_s^+\pi^+\pi^-$, an analogous formalism gives a single broad peak in the $\pi^+\pi^-$ spectrum and a partial width of $7.0^{+1.8}_{-1.3}$~keV.
The different dipion spectra provide a way to test the decay mechanisms considered for the two states and thus the internal structure of the axial-vector charm-strange mesons.

\begin{acknowledgements}
We thank Xiong-Hui Cao, Meng-Lin Du, Hans-Werner Hammer, Hao-Jie Jing, Jos\'e~R.~Pel\'aez, Lin Qiu, and Shu-Ming Wu for valuable discussions and Wen-Bin Qian and Lin-Xuan Zhu for providing the efficiency-corrected data.
This work is supported in part by the National Natural Science Foundation of China (NSFC) under Grants No.\ W2543006, No.\ 12125507, No.\ 12361141819, and No.\ 12447101;
by the National Key R\&D Program of China under Grant No. 2023YFA1606703;
by the Chinese Academy of  (CAS) under Grant No.~YSBR-101;
and by Deutsche Forschungsgemeinschaft (DFG) under Grant No. 525056915
and under Germany's Excellence Strategy -- EXC 3107 -- Project-ID~533766364.
In addition, U.-G.M. and C.H. thank the CAS President's International Fellowship Initiative (PIFI) under Grant Nos. 2025PD0022 and 2025PD0087, respectively, for partial support.
\end{acknowledgements}

\appendix

\section{The scalar three-point loop function in dispersive representation}
\label{app:three-point}
\begin{figure}[htbp]
	\centering
	\includegraphics[width=0.45\textwidth]{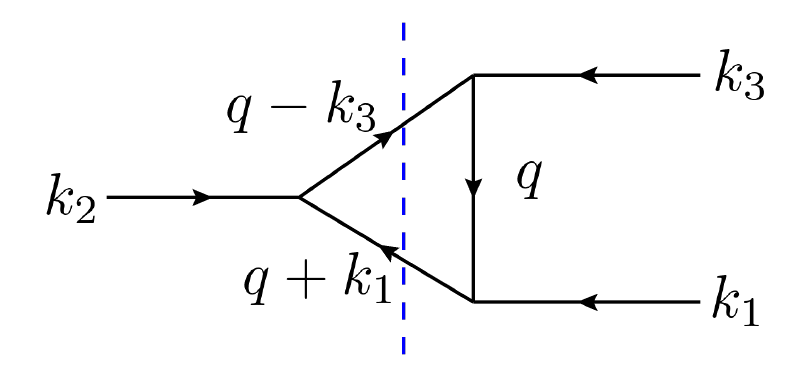}
	\caption{ \label{fig:c0}Scalar triangle diagram corresponding to Eq.~\eqref{eq:c0}.}
\end{figure}
Consider a general scalar three-point Passarino-Veltman function $C_0$,
\begin{align}\label{eq:c0}
&C_0(k_1^2,k_2^2,k_3^2,m_1^2,m_2^2,m_3^2)=\frac1{i\pi^2}\int d^4q\notag\\
	&\phantom{}\frac{1}{[q^2-m_1^2+i\epsilon][(q+k_1)^2-m_2^2+i\epsilon][(q-k_3)^2-m_3^2+i\epsilon]}.
\end{align}
We can write down a dispersive representation of this loop integral. The Cutkosky rule replaces each propagator cut in Fig.~\ref{fig:c0} by $-2\pi i\,\theta(p^0)\delta(p^2-m^2)$, with $p$ the momentum in the corresponding propagator directed across the cut and $\theta$ is the Heaviside step function.
For convenience, here we introduce further the Mandelstam variables $t^\prime=k_2^2 = (k_1+k_3)^2$, which will be used as the dispersive variable, $s^\prime=(k_1-(q+k_1))^2=q^2$, and $u^\prime=(k_1+(q-k_3))^2$. In the reference frame with $\mathbf{k}_1 + \mathbf{k}_3 = 0$, they related by 
\begin{align}
	&u^\prime(t^\prime,\Delta_{t^\prime},z)=s^\prime(t^\prime,-\Delta_{t^\prime},-z)=\notag\\
	&\phantom{xxx}\quad+\frac12\left(\Delta^\prime-t^\prime {+}\frac{\Delta_{t^\prime}}{t^\prime}-\frac{ \kappa(t^\prime)}{t^\prime}z\right),
\end{align}
where $\Delta_{t^\prime}=(m_2^2-m_3^2)(k_1^2-k_3^2)$ (note that $\Delta_s=(\mpi^2-\mpi^2)(\mdse^2-\mds^2)=0$ in Eq.~\eqref{eq:s-channel-ut}), $z$ is the cosine of the angle between $\mathbf{k}_1$ and $\mathbf{q}+\mathbf{k}_1$, and
\begin{align}
	\Delta^\prime&=k_1^2+k_3^2+m_2^2+m_3^2,\\
	\kappa(t^\prime)&=\lambda^{1/2}(t^\prime,m_2^2,m_3^2)\lambda^{1/2}(t^\prime,k_1^2,k_3^2).
\end{align}
Then the discontinuity of $C_0$ is given by
\begin{align}\label{eq:discC0}
	&{\rm disc}\: C_0(t^\prime)=4i\int d^4 q\:\theta(-q^0-k_1^0)\theta(q^0-k_3^0)\notag\\
    &\phantom{xxxx}\times\frac{\delta\left((q+k_1)^2-m_2^2\right)\delta\left((q-k_3)^2-m_3^2\right)}{q^2-m_1^2+i 0}\notag\\
	&\phantom{}=2\pi i \theta(t^\prime-t_0^\prime)\frac{\lambda^{1/2}(t^\prime,m_2^2,m_3^2)}{2t^\prime}\int_{-1}^{1}dz\frac1{s^\prime(t^\prime,z)-m_1^2}\notag\\
	&\phantom{}=-\frac{2\pi i \theta(t^\prime-t_0^\prime)}{\lambda^{1/2}(t^\prime,k_1^2,k_3^2)}\left(\log\frac{Y(t^\prime)+\kappa(t^\prime)}{Y(t^\prime)-\kappa(t^\prime)}+2\pi i\theta(t_1^\prime-t^\prime)\right),
\end{align}
with 
\begin{equation}
	Y(t^\prime)=t^{\prime2}-t^\prime(\Delta^\prime-2m_1^2)+\Delta_{t^\prime}.
\end{equation}
Here, $t^\prime_0=(m_2+m_3)^2$ denotes the normal two-particle threshold, and $t'_{\rm ps}=(\sqrt{k_1^2}-\sqrt{k_3^2})^2$ is the external pseudothreshold. We denote the mass of the parent $D_{s1}$ state by $M$.
For diagram~(A), the normal threshold $t'_0=(M_D+M_K)^2\simeq 5.583\,\mathrm{GeV}^2$ lies above $t'_{\rm ps}=(M-M_\pi)^2\simeq 5.392\,\mathrm{GeV}^2$ for $D_{s1}(2460)$. The ordering is reversed for $D_{s1}(2536)$, for which $t'_{\rm ps}\simeq 5.750\,\mathrm{GeV}^2$. In both cases, $C_0^A$ is given by the normal-cut integral. For $D_{s1}(2536)$, whose mass lies above the $D^*K$ threshold, the branch of the logarithm in Eq.~\eqref{eq:discC0} is fixed by analytically continuing $k_1^2$ from below $(M_{D^*}+M_K)^2$ through the upper half-plane to $M^2+i\epsilon$. This prescription also applies to the segment $t'_0<t'<t'_{\rm ps}$ of the normal cut.

For diagram~(C), the normal threshold $t'_0=4M_K^2\simeq 0.983\,\mathrm{GeV}^2$ lies above $t'_{\rm ps}=(M-M_{D_s})^2$ for both parent states. The pseudothresholds are $0.242\,\mathrm{GeV}^2$ and $0.322\,\mathrm{GeV}^2$ for $D_{s1}(2460)$ and $D_{s1}(2536)$, respectively. In both cases, $C_0^C$ also receives the anomalous-cut contribution given in Eq.~(A.12), with the integration contour running from $t'_+$ to $t'_0$. The anomalous branch point is $t'_+\simeq 0.800\,\mathrm{GeV}^2$ for $D_{s1}(2460)$ and $t'_+\simeq (0.599-0.197\,i)\,\mathrm{GeV}^2$ for $D_{s1}(2536)$.

On the portion of the normal cut lying between $t'_{\rm ps}$ and $(\sqrt{k_1^2}+\sqrt{k_3^2})^2$, we adopt the convention
\begin{equation}
    \lambda^{1/2}(t',k_1^2,k_3^2)=+i\sqrt{-\lambda(t',k_1^2,k_3^2)},
\end{equation}
so that $\kappa(t')$ is purely imaginary. If $Y(t')$ changes sign within this interval, the term $2\pi i\,\theta(t'_1-t')$ in Eq.~\eqref{eq:discC0} ensures continuity of the logarithm as its argument crosses the negative real axis.
Here, $t'_1$ is the larger real root of
$Y(t')=0$, given by
\begin{equation}
	t_1^\prime=\frac12(\Delta^\prime-2m_1^2)+\sqrt{\frac14\left(\Delta^\prime-2m_1^2\right)^2-\Delta_{t^\prime}}.
\end{equation}
In the absence of an anomalous cut, one can therefore write down an unsubtracted dispersion relation for $C_0(t^\prime)$
\begin{equation}\label{eq:C0DR}
	C_0(t^\prime)=\frac1{2\pi i}\int_{t_0^\prime}^\infty d x \frac{{\rm disc}\:C_0(x)}{x-t^\prime-i\epsilon}.
\end{equation} 

From the discontinuity of $C_0(t^\prime)$ given by Eq.~\eqref{eq:discC0}, 
one finds that $C_0$ exhibits logarithmic branch points $t_{\pm}^\prime$, which are the nonzero roots of $Y(t^\prime)^2-\kappa(t^\prime)^2=0$,
\begin{align}\label{eq:triangle-singularity}
	t_{\pm}^\prime={}& \frac{(k_1^2-k_3^2{-m_2^2 + m_3^2})^2}{4m_1^2}\notag\\
	&-\frac{\left(\lambda^{1/2}(k_1^2,m_1^2,m_2^2)\pm\lambda^{1/2}(k_3^2,m_1^2,m_3^2)\right)^2}{4m_1^2}.
\end{align}
The issue is that, as a function of the masses, the values of $t^\prime_\pm$ move through the complex $t^\prime$ plane.
The branch point $t_+^\prime$ can move from the second Riemann sheet onto the physical Riemann sheet through the normal threshold~\cite{Fronsdal:1964}.
Consequently, the integration contour in the dispersive integral needs to be deformed to account for
an additional anomalous contribution to the discontinuity ${\rm disc}\: C_0$, see Refs.~\cite{Lucha:2006vc,Mutke:2024tww,Junker:2019vvy,Baru:2020ywb,Hoferichter:2013ama} for further details.
For fixed external virtualities below their respective two-particle thresholds, $t_+^\prime$ lies on the physical sheet if~\cite{Mutke:2024tww} 
\begin{equation}\label{eq:condition}
	m_3 k_1^2+m_2 k_3^2>(m_2+m_3)(m_1^2+m_2 m_3).
\end{equation}

\begin{figure}[htbp]
	\centering
	\includegraphics[width=0.45\textwidth]{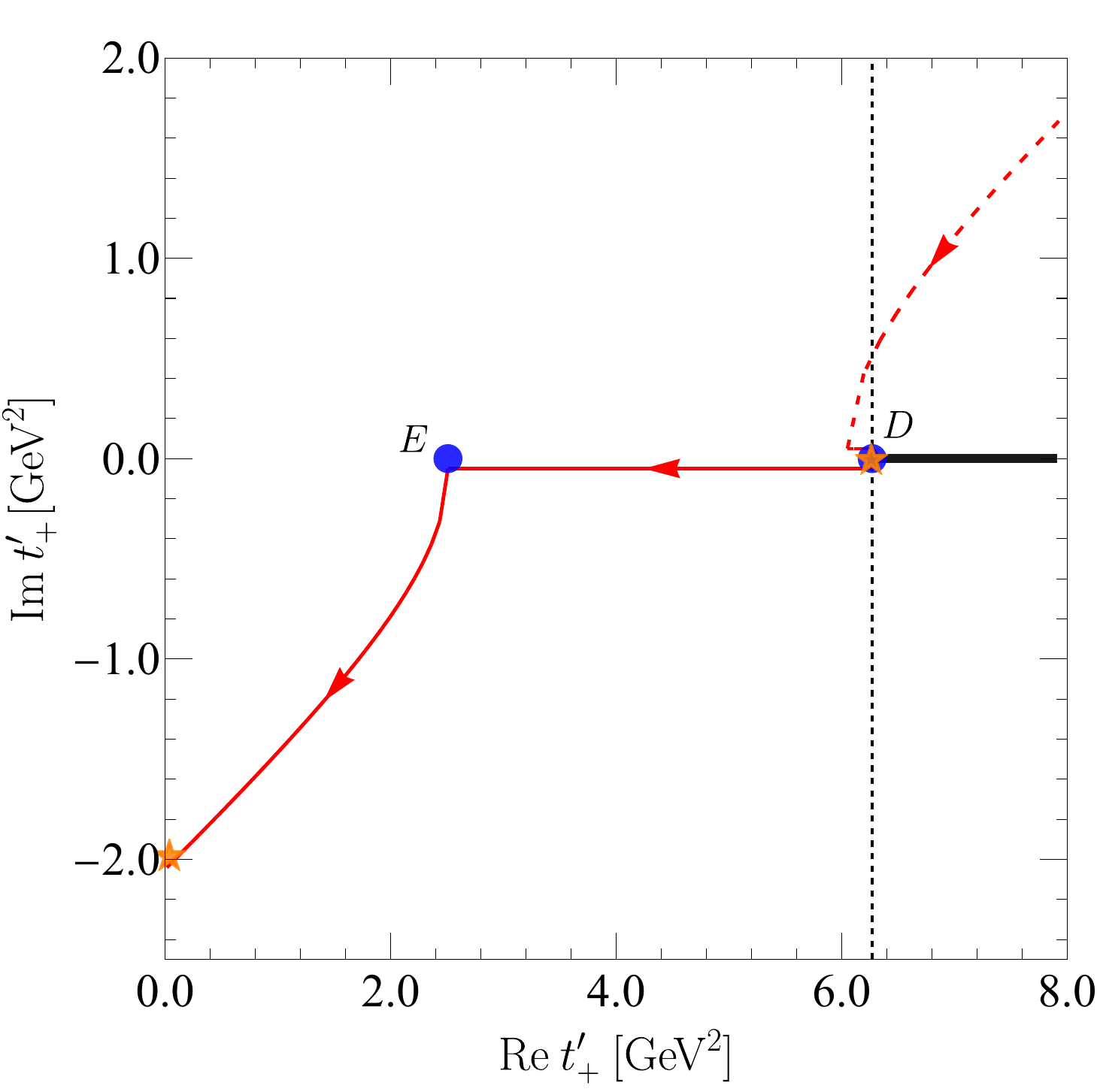}
	\caption{ \label{fig:tppath}Trajectory of the logarithmic branch point $t_+^\prime$ in the complex $t'$ plane upon varying $s$,
	for the $D^*K$ cut of the scalar three-point function $C_0^C(s)$ defined in the text. 
	The black line represents the unitarity cut, which begins at the threshold $(\mdstar+\mk)^2$. 
	Before the crossing at point $D$, the trajectory lies on the second sheet (dashed line). But as $s$ increases continuously, 
	it moves through the unitarity cut onto the physical sheet (solid line) at the blue circle $D$.
	The blue point $E$ marks the value of $t_+^\prime$ at the $K\bar K$ threshold $s=4\mk^2$, and 
	the orange stars mark the endpoints of the physical range of $s$, 
	spanning from $s=4\mpi^2$ to $s=(\mdse-\mds)^2$. }
\end{figure}
In Fig.~\ref{fig:tppath}, we present the trajectory of $t_+^\prime$ in the complex $t^\prime$ plan as increasing the value of $s$ 
for $C_0^C(s) \equiv C_0(\mdse^2, t', s, \allowbreak \mk^2, \mdstar^2, \mk^2)$. 
The two reference points, $D$ and $E$ (marked by blue dots in Fig.~\ref{fig:tppath}), correspond to $s=m_1^2(1+m_3/m_2)+m_3\left(m_2+m_3-k_1^2/m_2\right)$ and $s=4\mk^2$, respectively. 
At point $D$, $s=0.05417~{\rm GeV^2} < 4\mpi^2$ for the considered reaction in Fig.~\ref{fig:tppath}.
To ensure the correct analytic continuation of the locations of the branch point $t_\pm^\prime$, one must replace $k_1^2$ by $k_1^2+i\epsilon$ with some finite tiny $\epsilon$. Moreover, the product of two $\lambda$ functions in Eq.~\eqref{eq:triangle-singularity} should be evaluated using the convention $\lambda^{1/2}(a^2,b^2,c^2)=\sqrt{a^2-(b+c)^2}\sqrt{a^2-(b-c)^2}$~\cite{Mutke:2024tww}.  
For the dispersion relation in $s$ itself, we take $t^\prime=s$, $(k_1^2,k_3^2)=(\mdse^2,\mds^2)$, and $(m_1,m_2,m_3)=(\mdstar,\mk,\mk)$. Equation~\eqref{eq:condition} is satisfied for this assignment, so $C_0^C(s)$ has an anomalous cut.

The anomalous discontinuity across the logarithmic branch cut is given by~\cite{Mutke:2024tww}
\begin{equation}\label{eq:discA}
	{\rm disc}_{\rm an}\: C_0(t^\prime)=-\frac{4\pi^2 i}{\sqrt{-\lambda(t^\prime,k_1^2,k_3^2)}}.
\end{equation}
In the presence of the anomalous threshold $t_+^\prime$ on the physical sheet 
the dispersive representation of $C_0(t^\prime)$ therefore modifies to
\begin{align}\label{eq:C0DRA}
	C_0(t^\prime)={}&\frac1{2\pi i}\int_{t_0^\prime}^\infty d x \frac{{\rm disc}\:C_0(x)}{x-t^\prime-i\epsilon}\notag\\
	&+\frac1{2\pi i}\int_0^1 dx \frac{d t_x}{d x}\frac{{\rm disc}_{\rm an}\:C_0(t_x)}{t_x-t^\prime-i\epsilon},
\end{align}
where the path of integration $t_x(x)$ can be chosen as a straight line connecting threshold $t_0^\prime$ and the logarithmic branch point $t_+^\prime$,
\begin{equation}
	t_x(x)=x t_0^\prime+(1-x) t_+^\prime.
\end{equation}

For $C_0^C(s)$ in Eq.~\eqref{eq:C0C}, the subtraction point $s_0=(\mdse-\mds)^2$ is a zero of $\lambda(s,\mdse^2,\mds^2)$, which appears in the denominators of the reduction of the tensor coefficients $C_i^C$ to $C_0^C$. The corresponding pole of ${\cal M}_C$ at $s_0$ is spurious and cancels only for the exact value of $\alpha_C\equiv C_0^C(s_0)$, which follows from the reduction itself,
\begin{align}\label{eq:C0Cs0}
	\alpha_C={}&\frac{1}{(\mdse-\mds)(\mk^2-\mdstar^2+\mdse\mds)}\notag\\
	&\times\Big[(\mdse-\mds)B_0(s_0,\mk^2,\mk^2)\notag\\
	&\phantom{xx}+\mds B_0(\mds^2,\mdstar^2,\mk^2)\notag\\
	&\phantom{xx}-\mdse B_0(\mdse^2,\mdstar^2,\mk^2)\Big].
\end{align}
The slope $\beta_C=dC_0^C(s)/ds|_{s=s_0}$ is obtained in the same way from the next order of the expansion around $s_0$. Therefore, the two subtraction constants in Eq.~\eqref{eq:C0C} are not free parameters.

\section{Partial-wave integrals}\label{app:deformpw}
\begin{figure}[htbp]
	\centering
	\includegraphics[width=0.5\textwidth]{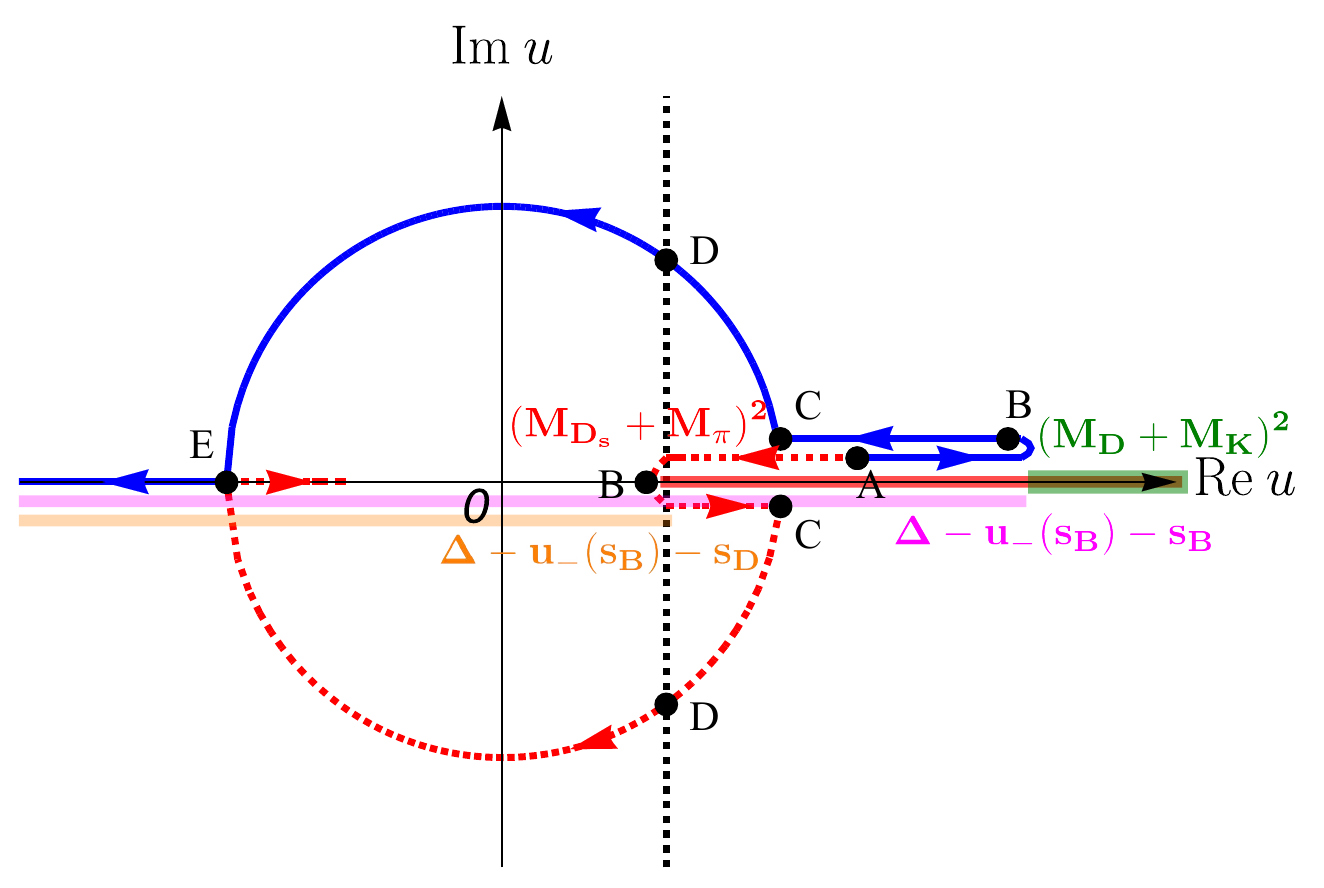}
	\caption{ \label{fig:upwa}Trajectories of the integration limits $u_+(s)$ (blue solid) and $u_-(s)$ (red dashed) in Eq.~\eqref{eq:pwau} as $s$ varies.  The vertical dashed line marks the unitarity threshold of the transition amplitude $T(u)$ of $DK\to D_s \pi$, beyond which the unitarity cut (red) appears in the complex $u$ plane. The corresponding cuts from the crossed $t$-channel amplitude $T(t)$ are shown in magenta and orange for two different energy points, $s_B$ and $s_D$. Here $u_-(s_B)=(\mds+\mpi)^2$, see the text for details. In addition, the right-hand cut from the scalar three-point loop function $C_0^A(u)$ is shown in green. }
\end{figure}

For closer inspection, we rewrite the angular averages in Eq.~\eqref{eq:Swave} as an integral over the complex $u$ plane,
\begin{equation}\label{eq:pwau}
	{\cal M}_i^0(s)=-\frac{s}{\kappa_s(s)}\int_{u_-(s)}^{u_+(s)} d u \:{\cal M}_{i,\lambda=0}(s, t, u),
\end{equation}
with the integration limits $u_\pm(s)=\frac12(\Delta -s\pm \kappa_{s}(s)/s)$.
A similar transformation can also be applied to the $D1$ and $D3$ partial waves.
To obtain the correct analytic behavior, the squared mass of the initial particle in the three-body decay process under study, $\mdse^2$ in our case, must be assigned an infinitesimal positive imaginary part, $\mdse^2+i\epsilon$~\cite{Bronzan:1963mby, Niecknig:2012sj}. Thus,
\begin{equation}
	u_\pm(s, \mdse^2+i\epsilon)=u_\pm(s, \mdse^2)+i \epsilon \frac{\partial u_\pm(s, \mdse^2)}{\mdse^2} +\mathcal{O}(\epsilon^2) .
\end{equation}
Explicitly it becomes
\begin{align}
	2u_+(s)& =
	\begin{cases}
		\Delta-s+|\kappa_s(s)|/s+i\epsilon, & \text{if } s \in [s_A, s_C] , \\
		\Delta-s+i|\kappa_s(s)|/s, & \text{if } s \in (s_C, s_E],\\
		\Delta-s-|\kappa_s(s)|/s, & \text{if } s \in (s_E, \infty),
	\end{cases}\notag\\
	2u_-(s)& =
	\begin{cases}
		\Delta-s-|\kappa_s(s)|/s+i\epsilon, & \text{if } s \in [s_A, s_B] , \\
		\Delta-s-|\kappa_s(s)|/s-i\epsilon, & \text{if } s \in (s_B, s_C],\\
		\Delta-s-i|\kappa_s(s)|/s, & \text{if } s \in (s_C, s_E],\\
		\Delta-s+|\kappa_s(s)|/s, & \text{if } s \in (s_E, \infty),
	\end{cases}
\end{align}
with 
\begin{align}
	&s_A=4\mpi^2,\quad s_B=\frac{\mpi(\mdse^2-\mds^2)}{\mds+\mpi},\notag\\
	&s_C=(\mdse-\mds)^2,\quad s_E=(\mdse+\mds)^2,\notag\\
	&s_D=\mdse^2-\mds^2-4\mds\mpi.\notag
\end{align}
The trajectories of the integration limits in the complex $u$ plane for the partial wave projection of ${\cal M}_A$ are presented in Fig.~\ref{fig:upwa}. Note that only diagram~(A) in Fig.~\ref{fig:decay} generates a right-hand cut that depends on $u$.

\begin{figure}[htbp]
	\centering
	\includegraphics[width=0.47\textwidth]{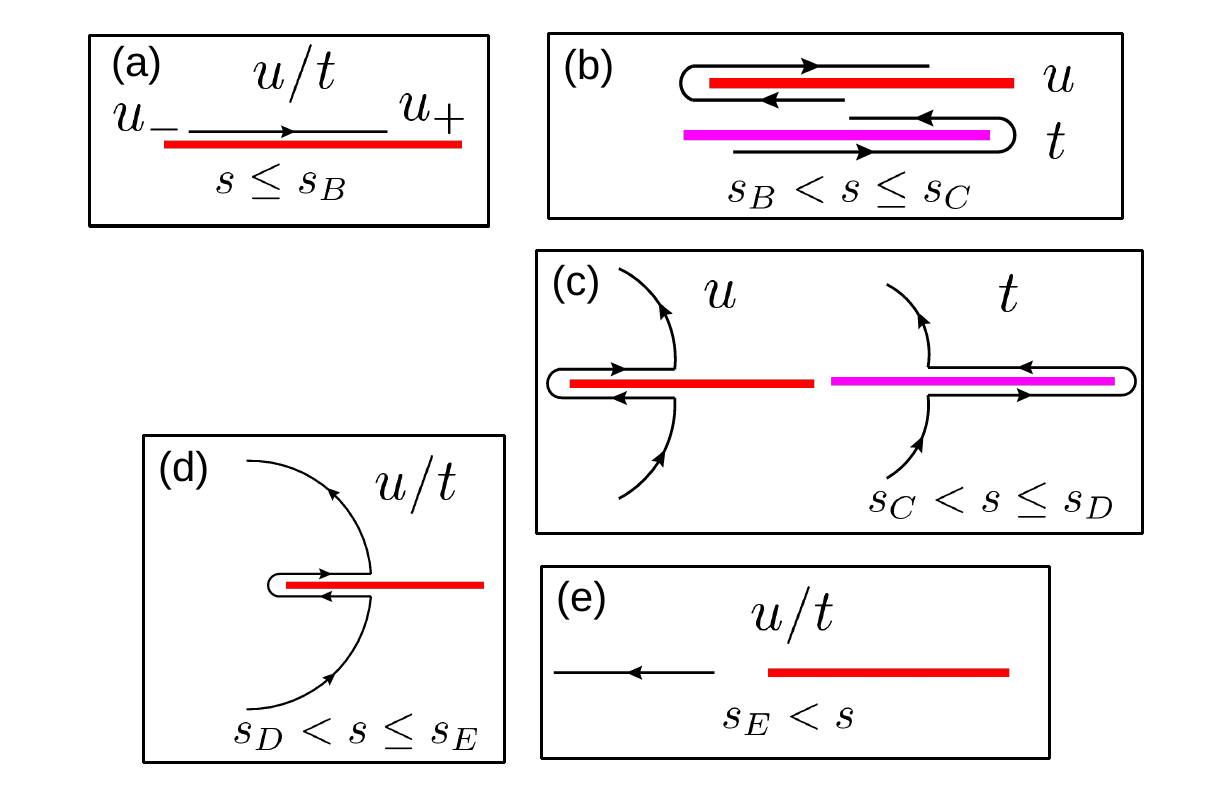}
	\caption{ \label{fig:pwapath}Integration path for evaluating Eq.~\eqref{eq:pwau}. Red and magenta bands represent the unitarity cuts from transition amplitudes $T(u)$ and $T(t)$ in Eq.~\eqref{eq:ampA}. The integral paths, shown as the black lines, extend from $u_-(s)$ to $u_+(s)$.   }
\end{figure}

The integration path deformation depicted in Fig.~\ref{fig:pwapath} is chosen for evaluation of angular averages. 
For $s_A\leq s < s_B$, both $u_-$ and $u_+$ remain above the unitarity cut, allowing the standard partial-wave projection with straight-line integration, as illustrated in panel (a) of Fig.~\ref{fig:pwapath}. No path deformation is required in this region. 
Starting from $s=s_B$, the lower limit $u_-$ moves around the unitarity threshold $(\mds+\mpi)^2$ onto the lower half plane, causing the straight line integration between $u_-(s)$ and $u_+(s)$ to cross the branch cut. 
Note that in the interval of $s_B< s \le s_D$, the branch cuts from the $u$-channel (red band in Fig.~\ref{fig:upwa}) and $t$-channel (magenta band) overlap, requiring separate deformations for their contributions to ${\cal M}_A$.
For $s_B< s \le s_C$, the integration path for the $u$-channel term of ${\cal M}_A$ follows $u_-(s)$ up to 
point B, bypasses the threshold $(\mds+\mpi)^2$, and reaches $u_+(s)$ along its trajectory, as shown in Fig.~\ref{fig:pwapath} (b).
A similar deformation is applied to avoid the $t$-channel cut. 
When $s_C< s \le s_D$, the $u$-channel contour connects $u_-(s)$ to the lower rim, goes around the threshold $(\mds+\mpi)^2$, and follows the upper rim back to $u_+(s)$, as shown in Fig.~\ref{fig:pwapath}~(c). 
For the $t$-channel, the path follows the $u_-$ trajectory up to point C, 
then moves along the lower rim of the branch cut to the branch point $\Delta-u_{-}(s_B)-s$, turns around,
and returns to C along the upper rim of the cut. 
The final segment follows $u_+$ trajectory to $u_+(s)$, similar to the $u$-channel case, as depicted in panel (c) of Fig.~\ref{fig:pwapath}.
For $s_D< s \le s_E$, both $u$- and $t$-channel deformations follow a contour similar to the $u$-channel in case (c), as shown in panel (d) of Fig.~\ref{fig:pwapath}.
Beyond $s_E$, both $u_-(s)$ and $u_+(s)$ move from point E in opposite directions along the real axis in the complex $u$ plane: $u_-(s)$ approaches zero from below, while $u_+(s)$ tends to
negative infinity as $s$ goes infinity. No deformation is needed in this region, see panel (e)
of Fig.~\ref{fig:pwapath}.

Special care has to be taken at the singularities of the Jacobian in Eq.~\eqref{eq:pwau}, namely, $\kappa_s(s)=0$, which would enter the dispersion integrals in Eq.~\eqref{eq:fullS}. $\kappa_s(s)$ vanishes at $s_A$, $s_C$ and $s_E$.
At the zeros $s_A$ and $s_E$, the integration paths in panel~(a) and (e) of Fig.~\ref{fig:pwapath} shrink to a point, resulting in a finite limit for the angular averages. Consequently, no numerical issues arise in the evaluation of the dispersion relation. 
For the zero $s_C$, however, the situation is not that simple. We take the strategy introduced in Ref.~\cite{Colangelo:2018jxw}, where the angular integration paths in regions~(b) and (c)
are decomposed into three segments: 
(i) a straight line from $u_-(s)$ to the point 
$\bar{u}=[u_-(s)+u_+(s)]/2$ on the lower rim of the branch cut, 
(ii) a symmetric horseshoe and (iii) a straight line connecting the point $\bar{u}$
on the upper rim to $u_+(s)$.
The segments (i) and (iii) stay finite and shrink to a point as $s$ approaches $s_C$.
The horseshoe (ii) is present only within the interval $s_B< s \le s_D$.
For the kernel~(A), the Jacobian in Eq.~\eqref{eq:pwau} and the contractions in Eq.~\eqref{eq:Qdef} combine to a factor $(s_C-s)^{-3/2}$ in the reduced amplitude, and we write
\begin{equation}\label{eq:LAbar}
	L_A(\beta_A,s)=\frac{\bar{L}_A(\beta_A,s)}{(s_C-s)^{3/2}},
\end{equation}
where $\bar{L}_A$, with the horseshoe included, is finite at $s_C$. For $s>s_C$ the branch of $(s_C-s)^{3/2}$ is fixed by the same prescription $\mdse^2+i\epsilon$, i.e., $s_C\to s_C+i\epsilon$. The dispersion integral of the kernel (A) in Eq.~\eqref{eq:fullS} then reads
\begin{align}\label{eq:IA}
	&\frac{s}{\pi}\int_{s_A}^{s_{\max}} ds^\prime \frac{\sin\delta(s^\prime)\: L_A(\beta_A, s^\prime)}{|\Omega_0(s^\prime)|(s^\prime-s-i\epsilon)s^\prime}\notag\\
	&\phantom{xx}=s\int_{s_A}^{s_{\max}} ds^\prime \frac{F(s^\prime)}{(s^\prime-s-i\epsilon)(s_C-s^\prime+i\epsilon)^{3/2}},\notag\\
	&F(s^\prime)=\frac{\phi(s^\prime)}{s^\prime}\bar{L}_A(\beta_A, s^\prime),\quad \phi(s^\prime)=\frac{\sin\delta(s^\prime)}{\pi |\Omega_0(s^\prime)|}.
\end{align}
By subtracting the value and the slope of $F$ at $s_C$ with the help of an auxiliary factor $h(s)$, which equals 1
at $s_C$ but vanishes at $s_A$ and $s_{\max}$, the integral can be evaluated without encountering numerical instabilities,
\begin{align}\label{eq:IAsub}
	&\int_{s_A}^{s_{\max}} ds^\prime \frac{F(s^\prime)}{(s^\prime-s-i\epsilon)(s_C-s^\prime+i\epsilon)^{3/2}}\notag\\
	={}&F(s_C)\, G(s)+b\, G_1(s)\notag\\
	&+\int_{s_A}^{s_{\max}} ds^\prime \frac{F(s^\prime)-h(s^\prime)\left[F(s_C)+b\,(s^\prime-s_C)\right]}{(s^\prime-s-i\epsilon)(s_C-s^\prime+i\epsilon)^{3/2}},
\end{align}
with $b=F^\prime(s_C)-F(s_C)h^\prime(s_C)$. The remaining integrand is finite at $s_C$. The specific form of the factor $h(s)$ is not essential. Here, we adopt a parabolic function, $h(s)=(s-s_A)(s_{\max}-s)/[(s_C-s_A)(s_{\max}-s_C)]$, as proposed in Ref.~\cite{Colangelo:2018jxw}.
The singular parts of the subtracted terms are known analytically,
\begin{align}\label{eq:G01}
	G(s)&=\int_{s_A}^{s_{\max}} ds^\prime \frac{h(s^\prime)}{(s^\prime -s-i\epsilon)(s_C-s^\prime+i\epsilon)^{3/2}},\notag\\
	G_1(s)&=\int_{s_A}^{s_{\max}} ds^\prime \frac{(s^\prime-s_C)\,h(s^\prime)}{(s^\prime -s-i\epsilon)(s_C-s^\prime+i\epsilon)^{3/2}}.
\end{align}
Furthermore, a more efficient numerical method for the evaluation of dispersion integration concerning the singularity at $s_C$ can be found in Ref.~\cite{Gasser:2018qtg}. 

\bibliographystyle{utphysmod.bst}
\balance
\bibliography{refs}

\end{document}